\pdfmapfile{+dstroke.map}
\documentclass[11pt,letterpaper,oneside]{article}
\usepackage[round,authoryear]{natbib}
\date{}
\usepackage{authblk}

\usepackage[margin=1in]{geometry}

\usepackage[utf8]{inputenc}
\usepackage[T1]{fontenc}
\usepackage{lmodern}

\usepackage{amsmath,amssymb,amsfonts,amsthm}
\usepackage{dsfont}
\usepackage{graphicx}
\usepackage{booktabs}
\usepackage{nicefrac}
\usepackage{microtype}
\usepackage{xcolor}

\usepackage[shortlabels]{enumitem}
\usepackage{subcaption}

\usepackage{algorithm}
\usepackage{algpseudocode}

\usepackage{url}
\usepackage{hyperref}
\usepackage[nameinlink,noabbrev]{cleveref}
\hypersetup{hidelinks}
\newtheorem{assumption}{Assumption}

\newtheorem{theorem}{Theorem}
\newtheorem{lemma}{Lemma}
\newtheorem{remark}{Remark}
\newtheorem{definition}{Definition}

\newenvironment{sketch}{\par
   \noindent \textit{Proof Sketch.} \rmfamily}

\newcommand{\be}{\begin{equation}}
\newcommand{\ee}{\end{equation}}

\DeclareMathOperator*{\argmax}{argmax}

\newcommand{\ra}{\rightarrow}
\newcommand{\R}{\mathbb{R}}

\newcommand{\lr}[1]{\left(#1\right)}

\newcommand{\bellman}{\mathcal{T}}

\newcommand{\Acal}{\mathcal{A}}
\newcommand{\Scal}{\mathcal{S}}
\newcommand{\Mcal}{\mathcal{M}}

\providecommand{\bigtimes}{\mathop{\vcenter{\hbox{\Large$\times$}}}}

\definecolor{wheat}{rgb}{0.98, 0.81, 0.69}

\newcounter{myitem}
\makeatletter
\newcommand{\myitem@label}{}
\renewcommand{\themyitem}{\myitem@label}

\newcommand{\myitem}[1]{\item[#1]\begingroup
    \let\textbf\@firstofone
    \protected@xdef\myitem@label{#1}\endgroup
  \refstepcounter{myitem}\protected@edef\@currentlabel{\myitem@label}}
\makeatother

\crefname{assumption}{Assumption}{Assumptions}
\Crefname{assumption}{Assumption}{Assumptions}
\crefname{corollary}{Corollary}{Corollaries}
\Crefname{corollary}{Corollary}{Corollaries}
\crefname{theorem}{Theorem}{Theorems}
\Crefname{theorem}{Theorem}{Theorems}
\crefname{lemma}{Lemma}{Lemmas}
\Crefname{lemma}{Lemma}{Lemmas}
\crefname{remark}{Remark}{Remarks}
\Crefname{remark}{Remark}{Remarks}
\crefname{definition}{Definition}{Definitions}
\Crefname{definition}{Definition}{Definitions}
\crefname{myitem}{item}{items}
\Crefname{myitem}{Item}{Items}
\crefname{algorithm}{Algorithm}{Algorithms}
\Crefname{algorithm}{Algorithm}{Algorithms}
\Crefname{appendix}{Section}{Sections}
\Crefname{subappendix}{Section}{Sections}

\title{Decentralized Q-Learning in Markov Potential Games\thanks{This material is based upon work supported by the National Science Foundation under Award No. ECCS-2340289 and supported in part by the Bezos Earth Fund’s AI for Climate and Nature Initiative.}}

\author{Onur \"Unl\"u}
\author{Eilyan Bitar}
\author{Francesca Parise}
\affil{\textit{School of Electrical and Computer Engineering}\\
Cornell University}

\begin{document}

\makeatletter
\begingroup
  \renewcommand{\@fnsymbol}[1]{}
  \maketitle
\endgroup
\makeatother

\begin{abstract}
  We propose a fully decentralized $Q$-learning dynamic for infinite-horizon discounted Markov potential games in which agents observe the global state and their own realized payoffs, but do not know the reward functions, the transition probabilities, the potential function, or the policies and the actions of the other players. In the proposed dynamic, each player maintains a local estimate of its continuation payoff for each state and action and updates its policy through a smoothed best response. {Importantly, the smoothing parameter is adjusted by using an online estimate of the aggregate discounted state-visitation mass across initial states, so that players explore more in rarely visited states while exploitation is encouraged in states that are frequently visited.} We prove that the induced policy sequence converges almost surely to a set of approximate Nash equilibria of the Markov potential game, with an approximation guarantee that depends only on easily computable parameters. We illustrate the performance of the proposed learning dynamic via numerical experiments on a routing game and compare it with existing independent learning schemes based on persistent $\theta$-greedy exploration.
\end{abstract}

\section{Introduction}
Markov games provide a canonical model for strategic interactions in dynamic environments.  Since their introduction by \citet{ref:Shapley53}, they have become a central tool for studying multi-agent reinforcement learning, where the actions of one agent affect not only its immediate payoff, but also the future states encountered by all agents; see, e.g., \citep{ref:Littman94,ref:Busoniu08,ref:Zhang21}. This feature is essential in applications such as traffic routing, distributed resource allocation, energy management, robotic coordination, and algorithmic markets, where many decision makers repeatedly interact through a shared stochastic environment. In many of these systems, centralized coordination is either unavailable or undesirable. Moreover, agents may not know the state transition model, may not know their reward function, may not observe the actions or payoffs of the other agents, and may not even know that their environment is populated by other strategic learners. A central question is therefore whether equilibria can be learned by agents using local, payoff-based learning rules. The main difficulty in answering this question is that, in a Markov game, the payoff associated with an action is itself an unknown quantity that depends on the current joint policy and on the transition law. Thus, an agent cannot simply best respond to a known payoff vector, but must learn the relevant values while the policies of all agents are changing.

To make progress on the question above, we focus on the special class of Markov potential games.  Static potential games admit a scalar potential function whose changes exactly track the payoff changes induced by unilateral deviations \citep{ref:Monderer96_Potential}.  Markov potential games extend this idea to dynamic environments in which unilateral changes in a player's stationary policy are reflected in a common potential function. This structure includes important cooperative models, while still allowing heterogeneous rewards.
Exploiting this structure, we propose a learning dynamic that guarantees convergence to approximate Nash equilibria while being decentralized in a strong sense: each player only observes the current state, chooses its own action, receives its realized payoff, observes the next state, and updates only local objects indexed by its own state-action pairs. No player observes the joint action, the policies of its opponents, their rewards, the transition probabilities, or the potential function.

The proposed learning rule combines two main ingredients. First, each player maintains a local estimate $q_k^i(s,a^i)$ of the value of choosing its own action $a^i$ at state $s$, with the opponents implicitly averaged out through the play generated by the current policies. These estimates are updated using a $Q$-learning recursion on the state-action pairs visited by the player. Second, policies are updated at a slower timescale at visited states, by employing an entropy-smoothed best response to the current local $Q$-estimate. {Importantly, the smoothing parameter is scaled by an estimate of the aggregate discounted state-visitation mass across initial states. This design makes the policy update more exploratory at states with low visitation mass, and encourages exploitation at states that are frequently visited across possible initial conditions.} The result is a decentralized actor-critic type scheme in which the critic and the visitation estimates evolve on a fast timescale, while the policy evolves on a slow timescale.

\textbf{Our contributions.}  The main contributions of the paper are as follows.
\begin{enumerate}[(i)]
    \item \emph{A fully decentralized $Q$-learning dynamic for Markov potential games.}  We introduce a model-free learning rule in which each player uses only its own local action, realized payoff, and the common state trajectory. Most importantly, the proposed dynamic does not require observation of opponent actions. {The proposed algorithm is a continuing, one-transition-at-a-time asynchronous recursion: it does not require a simulator, a policy-gradient or advantage oracle, a policy-frozen evaluation phase, or knowledge of the potential function.} Moreover, exploration comes from the smoothed best response itself, with a smoothing parameter adapted to the learned aggregate visitation mass. The exploration is thus tightly coupled with the optimization problem instead of being uniform for each state.
    \item \emph{Almost-sure convergence to approximate Nash equilibria.}
    {We prove that the policy sequence generated by the proposed dynamic converges almost surely to the set of $\epsilon$-approximate Nash equilibria, with approximation guarantee $\epsilon$ depending only on the smoothing parameter, the logarithm of the action cardinality, and the discount factor.}
\end{enumerate}

\textbf{Related work and comparison.}  Our work builds on several strands of the literature on learning in games and multi-agent reinforcement learning.

\emph{Learning in Markov potential games.} Markov potential games have recently received significant attention because they form a tractable class of general-sum Markov games. A large body of work studies policy-gradient or natural-policy-gradient dynamics in this setting, see, for example, \citep{ref:Leonardos21,ref:Fox22,ref:Ding22,ref:RZhang21,ref:Sun24}. These results exploit the potential structure to show convergence to stationary points or equilibria and, in several cases, provide sample-complexity guarantees. { Although local rewards can be used to construct policy-gradient estimators without observing opponents' actions, they often require some form of coordinated sampling or an oracle model. For example, \citet[Eq.~(3)]{ref:Leonardos21} estimate a gradient from a trajectory generated while the policy at the current outer iterate is held fixed; \citet[Algorithm~2, Phase~1]{ref:Ding22} collect $K$ trajectories while all players use the fixed joint policy of the current outer iteration; and \citet[Algorithm~1]{ref:RZhang21} use an inner policy-evaluation phase of common length before each outer gradient update. The analyses of \citet[Lemma~2.1]{ref:Fox22} and \citet[Eq.~(7)]{ref:Sun24} are stated for exact marginalized advantages or exact policy evaluation. By contrast, our method is a continuing, asynchronous recursion in which each player updates from the current transition, without a policy-frozen evaluation phase, episodic reset, gradient or advantage oracle, or opponent-action observation.}

The closest work to ours is the decentralized actor-critic dynamic proposed in \citep{ref:Manxi23}. This work considers agents that, as in our setting, are oblivious to their opponents and update local $Q$-estimates on a faster timescale than policies. However, in contrast to our proposed dynamic, the algorithm in \citep{ref:Manxi23} ensures exploration using a $\theta$-greedy exploration scheme instead of smoothed best responses, leading to two main differences in convergence guarantees. First, their main convergence theorem \citep[Theorem 6]{ref:Manxi23} guarantees convergence to a super-level set of the potential function, and convergence to approximate Nash equilibria follows only under an additional potential-level assumption \citep[Assumption 7]{ref:Manxi23}, which is required to convert convergence to a super-level set into equilibrium convergence. In contrast, we prove convergence to the set of approximate Nash equilibria {without this potential-level condition; we also show how it can fail even in a one-state common-interest game in the example following \Cref{thm:main_decoup}.} Second, the approximation bound in our work is explicit and depends only on easily computable parameters. Moreover, our experiments on a routing game (taken from \citep{ref:Manxi23}) display that the $\theta$-greedy exploration scheme proposed in \citep{ref:Manxi23} can be empirically effective after tuning, but the theorem-admissible exploration probability can be so small  that practical learning becomes slow, whereas our proposed smoothing rule permits a substantially less conservative theoretical choice.

\emph{Independent learning in zero-sum and other stochastic games.}  A parallel line of work studies independent learning in zero-sum Markov games, for which the minimax structure provides a different source of tractability. Examples include decentralized $Q$-learning \citep{ref:Sayin21}, best-response and fictitious-play-type dynamics \citep{ref:Leslie20,ref:Sayin20,ref:Baudin22,ref:Baudin22b}, and recent finite-sample analyses of payoff-based independent learning \citep{ref:Chen24Payoff}. These works are complementary to ours as their convergence arguments rely on zero-sum structure, Shapley-type operators, or minimax Lyapunov functions which have no clear counterpart for Markov potential games. Beyond the zero-sum setting, \citet{ref:Manxi24} study the asymptotic behavior of a decentralized dynamic similar to the one in \citep{ref:Manxi23}, in general-sum Markov games, relying on a near-potential function and $\theta$-greedy exploration. Our learning dynamic instead exploits the exact potential structure and uses smoothed best responses.

\emph{Fictitious play.} We briefly mention that if one relaxes the independence requirement, other dynamics are possible. For example, fictitious play has successfully been used to study Markov games in the case of zero-sum \citep{ref:Leslie20,ref:Sayin20,ref:Baudin22}, identical interest \citep{ref:Baudin22b}, or single controller \citep{ref:Sayin22}. Recently, convergence of fictitious play to approximate equilibria has also been established for Markov potential games in \citep{ref:Unlu26}. In the fictitious play dynamic proposed in \citep{ref:Unlu26}, players update their beliefs on a slower timescale compared to their payoff estimates by using a smoothed best response, as in the dynamic we propose. However, the convergence analysis in \citep{ref:Unlu26} proceeds through an entropy-regularized Markov game in which the value function and the potential function are regularized with an entropy term that is taken with respect to the \textit{joint policy}. This joint-policy regularization preserves the Markov-potential property and is key to relating approximate Nash equilibria to fixed points of the smoothed best-response map. Crucially, this construction is not applicable in our information model since agents cannot observe opponent actions, hence they cannot compute the joint-policy regularization term. Overall, none of the results from the fictitious play literature apply to our setting since fictitious play requires players to be able to observe opponent actions. This is a strong requirement that is not met in many applications, such as cybersecurity problems, online advertising, ride-sharing systems, etc.
In contrast, the learning dynamic we propose works directly with local payoff-based estimates without opponent-action observations.

\emph{Stochastic approximation methods.}  Technically, our proof uses the ordinary-differential-inclusion view of stochastic approximation \citep{ref:Benaim99,ref:Borkar08} and, in particular, the two-timescale asynchronous stochastic approximation framework of \citet{ref:Leslie13}.  This framework is well suited to the present dynamic because different state-action components are updated at different random times and because the local value estimates must converge faster than policies.  The novelty in our use of this machinery lies in coupling it with the potential structure of Markov games under a strictly decentralized information model.

\textbf{Organization.} The paper is organized as follows. We provide a description of the setting of Markov games and Markov potential games in \Cref{sec:sto_intro}; we describe the decentralized $Q$-learning dynamic in \Cref{sec:dynamics}. We present the main convergence results of the proposed dynamic in \Cref{sec:main_res}. In \Cref{sec:numerics} we provide numerical experiments. We conclude the paper in \Cref{sec:Conclusion} with some remarks and future directions. All proofs are provided in the Appendix.

\section{Markov Games}\label{sec:sto_intro}

Formally, a Markov game with $N$ players is specified by the tuple
$\Mcal = \{ \Scal, \{\Acal^i\}_{i\in [N]}, p,\gamma,
\{r^i\}_{i\in [N]} \}$ where $\Scal$ is the finite common state space,
and $\Acal^i$ is the finite action space of player $i$ with
$\Acal:=\bigtimes_{i\in [N]} \Acal^i$ denoting the joint action space.
At each stage the game is in some state $s\in\Scal$, each player $i$
selects an action $a^i\in\Acal^i$, player $i$ receives the stage payoff
{$r^i(s,a)$, where $r^i:\Scal\times\Acal\to[0,\bar{r}]$},\footnote{We assume nonnegative rewards for convenience. The analysis
and convergence guarantee extend to bounded, possibly negative rewards,
with corresponding adjustments to the boundedness constants in the proof.}
and the next state $s'\in\Scal$ is drawn according to $p(s'|s,a)$.
The scalar $\gamma\in(0,1)$ is the common discount factor.

Players may randomize their actions through Markov stationary policies. For player $i$, such a policy is a map $\pi^i:\Scal\rightarrow \Delta(\Acal^i)$, and $\pi^i(s,a^i)$ denotes the probability assigned to action $a^i$ when the current state is $s$. We restrict our attention to Markov stationary strategies without loss of generality \citep{ref:Fink64}. We write $\Pi^i = \Delta(\Acal^i)^{|\Scal|} \subseteq[0,1]^{|\Acal^i|\cdot|\Scal|}$ for the policy space of player $i$, and $\Pi := \bigtimes_{i\in [N]}\Pi^i$ for the joint policy space. For an initial state $s\in S$ and a joint policy profile $\pi$, the corresponding discounted payoff of player $i$ is
\begin{equation}\label{eq:v_obj}
\textstyle  V^i_{\pi}(s) :=  \mathbb{E}_{\pi}\Big[\sum_{k=0}^\infty\gamma^kr^i(s_{k}, a_{k}) \,\Big\vert\, s_0=s\Big].
\end{equation}
Using \eqref{eq:v_obj}, the equilibrium notion is that no player should be able to improve its value by changing only its own Markov policy.
\begin{definition}\label{def:nash}
We say that a joint policy profile $\pi_*\in\Pi$ is an $\epsilon$-approximate Nash equilibrium for some $\epsilon\geq0$ if it satisfies
\begin{align}
V^i_{\pi_*^i, \pi_*^{-i}}(s) \geq V^i_{ \pi^i, \pi_*^{-i}}(s)-\epsilon, \quad \text{for all } \pi^i\in\Pi^i,\, i \in [N], s\in\Scal .
\end{align}
\end{definition}

Similar to the standard potential game definition for strategic-form games, a Markov potential game is a Markov game in which every unilateral policy change produces the same variation in an agent's value as in a common potential \citep{ref:RZhang21,ref:Sun24}.
\begin{definition}\label{def:pote}
We say that a Markov game $\mathcal{M}$ is a Markov potential game if there exists a total potential function $\Phi: \Scal\times \Pi \rightarrow\mathbb{R}$ that satisfies
\begin{align}
\Phi_{\bar{\pi}^i,\pi^{-i}}(s) - \Phi_{\pi^i,\pi^{-i}}(s) = V^i_{\bar{\pi}^i,\pi^{-i}}(s) - V^i_{\pi^i,\pi^{-i}}(s),
\end{align}
for all $s\in \Scal$, $i\in[N]$, and all $(\bar{\pi}^i,\pi^{-i}), (\pi^i,\pi^{-i})\in \Pi$.
\end{definition}

In this work, we view Markov games through an auxiliary stage game framework in which the payoffs are determined by \textit{$Q$-functions} representing the value of state-action pairs under a policy $\pi$, defined as
\begin{equation}
Q^i_{\pi}(s,a) = r^i(s, a) + \gamma \sum_{s'\in\Scal} p(s'\mid s,a)V^i_{\pi}(s'),\quad\forall (s,a)\in\Scal\times\Acal.
\end{equation}Note that $V^i_{\pi}(s)=\mathbb{E}_{a\sim\pi}[Q^i_\pi(s,a)]$ and $Q^i_{\pi} = \mathcal{T}^i_{\pi}Q^i_\pi $ where $\mathcal{T}^i_{\pi}$ is the Bellman operator for policy $\pi$ which is a contracting operator with a unique fixed point \citep{ref:Bellman52}.

In the setting we consider, the actual $Q$-functions are unknown as they depend on the joint policy and require knowledge of the reward function and state transition probabilities. In the algorithm suggested next, players estimate such $Q$-functions while playing the game and select actions according to their current estimate. Specifically, we consider the use of \textit{smoothed} best responses: given a payoff vector $q\in\mathbb{R}^{|A|}$, for some finite set $A$, the smoothed best response $\underline{\mathrm{br}}^{\tau}: \mathbb{R}^{|A|} \to \mathbb{R}^{|A|}$ can be defined as
\begin{align}\label{eq: BestResponse_tau}
\underline{\mathrm{br}}^{\tau}(q) = \argmax_{\mu\in \Delta(A)}\left\{\sum_{a\in A} \mu(a) q(a) +\tau H(\mu)     \right\},
\end{align}
where $H(\mu):= -\sum_{a\in A}\mu(a)\log\big(\mu(a)\big)$ is the Shannon entropy, which is commonly used as a regularization term. For $\tau>0$, \eqref{eq: BestResponse_tau} has a unique maximizer which corresponds to the well-known softmax operator given by
\begin{equation}\label{eq: BestResponse_tau_open}
\Big[\underline{\mathrm{br}}^{\tau}(q)\Big]_a:= \frac{\exp\big(q(a)/\tau\big)}{\sum_{a'\in A}\exp\big(q(a')/\tau\big)}, \quad \forall a\in A,
\end{equation}
where $\Big[\underline{\mathrm{br}}^{\tau}(q)\Big]_a$ denotes the probability assigned to action $a\in A$ by the best response policy $\underline{\mathrm{br}}^{\tau}(q)$ \citep{ref:Gao18}. Note that, as $\tau\rightarrow \infty$, the smoothed best response, $\underline{\mathrm{br}}^{\tau}(q)$, becomes a uniform distribution over the actions, and as $\tau\rightarrow 0$ it becomes an exact best response, which may be a set valued map.

\section{Decentralized Q-Learning Dynamic in Markov Potential Games}\label{sec:dynamics}
In this section we present a completely decentralized $Q$-learning dynamic for Markov potential games in which players cannot observe opponent actions and do not know their own reward functions and state transition probabilities. In this setting, players are oblivious to the existence of others as in \citep{ref:Sayin21,ref:Manxi23,ref:Manxi24} and need to estimate the performance of their local actions (since they have no access to the joint action). Specifically, in the proposed decentralized $Q$-learning scheme, at each stage $k=1,2,\dots$ , each player $i\in[N]$ forms an estimate of its local $Q$-function (denoted by $q^i_k(s,a^i)$) and uses this estimate to update its policy (denoted by $\pi_k^i$). In more detail, at the beginning of each stage, each player observes the current state $s_k$ and chooses an action $a^i_k$ by sampling
\be\label{eq:act_select_decoup}
a^i_k\sim\pi_{k-1}^i(s_k).
\ee
Since players lack knowledge of the reward functions and the transition probabilities they need to \textit{explore} new state-action pairs in order to properly estimate their continuation payoff. We consider a scheme in which this is done by using a smoothed best response, instead of an exact best response, with regularization parameter
{
\[
{\tau^i_k(s) = \frac{\tau}{\widehat D^i_k(s)},}
\qquad
\widehat D^i_k(s):=\sum_{s_0\in\Scal}\hat d^i_k(s\vert s_0),
\]
where $\hat d$ is an estimate of the discounted state-visitation
measure defined as
\begin{align}\label{eq:d_definition}
    d^{\pi}(s\vert s_0):= \mathbb{E}_{\pi}\Big[\sum_{k=0}^{\infty}\gamma^k \mathds{1}_{(s_k=s)}|s_0 \Big].
\end{align}
{The role of the factor $\widehat D^i_k(s_k)$ is to regulate how sharply player $i$ reacts to its current local value estimate as a function of the aggregate discounted visitation mass of the current state. When $\widehat D^i_k(s_k)$ is small, the current state has a small effect on the sum of the values across initial states; dividing $\tau$ by $\widehat D^i_k(s_k)$ then increases the smoothing parameter and induces exploration at times in which not playing optimally has little consequence. When $\widehat D^i_k(s_k)$ is larger, the smoothing parameter is smaller and the update becomes closer to the exact best response. Note that $\widehat{D}^i_k$ is not a counter of the number of times a state has been visited but rather an estimate of the discounted number of visits to a state under the current policy summed over all possible initial states.
}
In addition to this, players act cautiously in forming their policy estimates, in the sense that they do not disregard their current policies completely but instead update them as
\begin{align}\label{eq:d_pi_ent_decoup}
   &\pi^i_{k}(s_{k}) =\pi^i_{k-1}(s_{k})+ \beta_{\mathrel\#_k (s_{k})} \cdot\Big(\underline{\mathrm{br}}^{\tau^i_{k-1}(s_k)}\big( q^{i}_{k-1}(s_{k},\cdot )\big)  - \pi^i_{k-1}(s_{k}) \Big);
\end{align}
\begin{algorithm}[t!]
\caption{Decentralized $Q$-learning dynamic for Markov potential games}
\label{alg:Decoup_alg}
\begin{algorithmic}[1]
\State {\bf Initialize:} $\pi_0^i(s)=\frac{\textbf{1}}{|\Acal^i|}$, $q^i_0(s,a^i)\in[0,\frac{\bar{r}}{1-\gamma}]$, $\hat d^{i,\bar{s}}_0(s,a^i)\in(0,\frac{1}{1-\gamma}]$ for all $s,\bar{s}\in\Scal$, $a^i\in\Acal^i$, $i\in[N]$.
\For{Each stage $k\geq 1$, each player $i\in[N]$}
\State {\bf Observe} the current state $s_k$,
\State {\bf Take action} $a^i_k$ according to \eqref{eq:act_select_decoup}.\label{step:play_decentralized}
\State {\bf Observe} the realized reward $r^i_k:=r^i(s_k,a_k)$, and the next state $s_{k+1}$.
\State {\bf Compute} $q_{k}^{i}(s_{k},a^i_{k})$ according to \eqref{eq:d_q_ent_decoup} using $(s_{k},a^i_{k},r^i_{k},s_{k+1})$ .
\State {\bf Compute} $\hat{d}_{k}^{i,s}(s_{k},a^i_{k})$ for all $s\in\Scal$ according to \eqref{eq:d_decoup} using $(s_{k},a^i_{k},s_{k+1})$ .
\State {\bf Compute} $ \pi _{k}^{i}(s_{k})$ according to \eqref{eq:d_pi_ent_decoup}.
\EndFor
\end{algorithmic}
\end{algorithm}
note that players only update their policies at the state they visit, hence they also track the number of times they visit each state (denoted by $\#_ks$) which they use in their updates through the step-size $\beta_{\#_ks}\in(0,1]$ specific to each state. Once players observe the transitioned state $s_{k+1}$ (after playing $a_{k}$ at state $s_{k}$) they follow a $Q$-learning type of update for their $Q$-estimates given by
\begin{align}\label{eq:d_q_ent_decoup}
&q_+^i =  r^i_{k}  +\gamma \textstyle{\mathbb{E}_{a^i\sim\pi^i_{k-1}(s_{k+1})}} \left[q^i_{k-1}(s_{k+1}, a^i)  \right]\nonumber\\
& q^{i}_{k}(s_{k},a_{k}^i) = q^{i}_{k-1}(s_{k},a^i_{k})+ \alpha_{     \mathrel\#_k(s_{k},a^i_{k})} \cdot \left(q_+^i- q^{i}_{k-1}(s_{k},a^i_{k}) \right),
\end{align}
where players only update the estimate for the visited state-action pair and hence use a state-local action pair specific stepsize $\alpha_{\#_k(s,a^i)}\in(0,1]$ with $\#_k(s,a^i)$ representing the number of times a state-action pair $(s,a^i)$ is visited up to and including stage $k$. Similarly, players update their estimates of the discounted
state-visitation measure through the following update
\begin{align}\label{eq:d_decoup}
&\hat d^{i,s}_{+} =  \mathds{1}_{\{s_{k}=s\}}  + \gamma \textstyle{\mathbb{E}_{a^i\sim\pi^i_{k-1}(s_{k+1})}} \left[\hat{d}^{i,s}_{k-1}(s_{k+1},a^i)  \right] &&\forall s\nonumber\\
&   \hat{d}^{i,s}_{k}(s_{k},a^i_{k}) = \hat{d}^{i,s}_{k-1}(s_{k},a^i_{k} ) + \alpha_{     \mathrel\#_k(s_{k},a^i_{k} )} \cdot \left( \hat d^{i,s}_{+}  - \hat{d}^{i,s}_{k-1}(s_{k},a^i_{k} ) \right), &&\forall s
\end{align}
{Intuitively, $\hat{d}^{i,s}_{k}(s_{k},a^i_{k})$ represents how often a state, $s$, is visited starting from $s_k$ and playing action $a^i_k$. This is then used to construct, for each initial state $s_0\in\Scal$,
an estimate of the discounted state-visitation measure,
\begin{equation}
    \hat{d}^{i}_{k}(s\vert s_0):= \sum_{a^i\in\Acal^i}\pi^i_{k}(s_0,a^i)\hat{d}^{i,s}_{k}(s_0,a^i),
\end{equation}
and the corresponding aggregate visitation estimate $\widehat D^i_k(s):=\sum_{s_0\in\Scal}\hat d^i_k(s\vert s_0)$.}
We provide a summary of the decentralized $Q$-learning dynamic for Markov potential games in \Cref{alg:Decoup_alg}.\footnote{{Initializing $\hat{d}^{i,\bar{s}}_0(s,a^i)>0$ causes $\widehat D^i_k(s)$ to stay positive for all $k$ and all $s\in\Scal$, hence rendering $\tau_k$ well defined.}}

\section{Convergence Analysis}\label{sec:main_res}

In this section, we present the main result regarding convergence of the proposed decentralized $Q$-learning dynamic in Markov potential games, under the following standard assumptions.

\begin{assumption}[{Weak irreducibility}]\label{as:spec_basic}
    {There exists at least one stationary joint policy under which the induced Markov chain over the state space $\Scal$ is irreducible and aperiodic.}
\end{assumption}
{Under \Cref{as:spec_basic}, any policy that assigns positive probability to every action induces an irreducible and aperiodic Markov chain over state-action pairs; see \Cref{lem:MC_ergodic}. This property ensures that every state-action pair continues to be visited at a comparable asymptotic frequency, as required by the asynchronous stochastic-approximation argument.}
In addition to \Cref{as:spec_basic} on the state transition dynamics of the game, we make the following standard assumptions on the stepsizes $\{\alpha_{m}\}_{m=0}^{\infty}$, $ \{\beta_{m}\}_{m=0}^{\infty}$.

\begin{assumption}\label{as:stepsize}
The step size sequences \( \{\alpha_{m} \in  (0,1]\}_{m=0}^{\infty}\) and \( \{\beta_{m}\in{(0,1]}\}_{m=0}^{\infty} \) satisfy
\begin{itemize}
    \myitem{\textbf{(i)}}\label{asitem1} \textbf{Monotone \& non-summable:} The sequences $\{\alpha_{m}\}_{m=0}^{\infty}$, and $ \{\beta_{m}\}_{m=0}^{\infty}$ are non-increasing in $m$, and satisfy {$\sum_{m=0}^{\infty} \alpha_{m} = \infty $ and $\sum_{m=0}^{\infty} \beta_{m} = \infty $},
    \myitem{\textbf{(ii)}}\label{asitem2} \textbf{Square-summable:} \(\sum_{m=0}^{\infty}\alpha_{m}^{2}<\infty\) and \(\sum_{m=0}^{\infty}\beta_{m}^{2}<\infty\),
    \myitem{\textbf{(iii)}}\label{asitem3} \textbf{Bounded decay:} \(\sup_m \alpha_{\lfloor xm \rfloor}/\alpha_{m} < \infty\), \(\sup_m \beta_{\lfloor  xm\rfloor}/\beta_{m} < \infty\) for all \(x\in (0,1)\),
    \myitem{\textbf{(iv)}}\label{asitem4} \textbf{Two-timescales:} \(\lim_{m\ra\infty}\beta_{m}/\alpha_{m} = 0\).
\end{itemize}
\end{assumption}

Assumption \ref{as:stepsize}:\ref{asitem1}-\ref{asitem2} imposes the standard stochastic-approximation requirements on the stepsize sequences \citep{ref:Borkar08, ref:Benaim99}.  Assumption \ref{as:stepsize}:\ref{asitem3}-\ref{asitem4} contains the additional conditions needed to handle asynchronous stochastic approximation schemes \citep{ref:Leslie13}.  In particular, Assumption \ref{as:stepsize}:\ref{asitem3} ensures that the effective stepsizes associated with different asynchronous updates remain comparable.  Assumption \ref{as:stepsize}:\ref{asitem4} imposes the two-timescale separation used in our analysis: the $Q$-function estimates, $\{q^i_k\}_{k=0}^{\infty}$, evolve on the faster timescale, while the policies, $\{\pi^i_k\}_{k=0}^{\infty}$, evolve on the slower timescale. The standard polynomial choice of step-sizes $\alpha_m = a (m+1)^{-c}$, $ \beta_m = b (m+1)^{-c'},$ with \(1/2<c<c'\leq 1\) and positive scalars \(0<a,b\leq1\), satisfies \Cref{as:stepsize}.

\begin{theorem}\label{thm:main_decoup}
Consider a Markov potential game, suppose that each player follows \Cref{alg:Decoup_alg}, and that \Cref{as:spec_basic,as:stepsize} hold;  then with probability 1, $ \pi_{k}$ converges as $k\rightarrow \infty$ to the set of $\epsilon$-approximate Nash equilibria of the Markov game, provided that {${0<\tau}\leq \epsilon\frac{1-\gamma}{\max_i\log|\Acal^i|}$}.
\end{theorem}
\begin{sketch}
We build the proof of \Cref{thm:main_decoup} upon the framework of two-timescale asynchronous stochastic approximation, see \citep{ref:Leslie13} for a complete exposition.
\begingroup
We first show that the players learn the values and discounted state visitation associated with their changing policies, and then use these quantities to analyze the policy updates.

Because $\beta_m/\alpha_m\to0$, policies change more slowly than the $Q$ and visitation estimates and hence the policy is effectively frozen over the fast-timescale. For a fixed policy, the dynamics of the $Q$ and visitation estimates are given in \eqref{eq:q_fast_block}--\eqref{eq:d_fast_block} in \Cref{subsec:verification} and are governed by $\gamma$-contracting operators. The fast-timescale conclusion of \Cref{thm:SlowConvergence} in Appendix \ref{sec:PerkinsSA} then gives that, almost surely,
\[
q_k^i(s,a^i)-Q_{\pi_k}^i(s,a^i,\pi_k^{-i})\longrightarrow0,\text{ and }
\widehat D_k^i(s)-D^{\pi_k}(s)\longrightarrow0,
\]
where $Q_\pi^i(s,a^i,\pi^{-i})
= \mathbb{E}_{a^{-i}\sim\pi^{-i}}[Q_\pi^i(s,a^i,a^{-i})]$
and $D^\pi(s)=\sum_{s_0\in\Scal}d^\pi(s\vert s_0)$ sums discounted
visitation over all initial states. Every player's aggregate visitation
estimate $\widehat D_k^i(s)$ tracks the same policy-dependent quantity
$D^{\pi_k}(s)$, with tracking error tending to zero almost surely.

Assuming convergence of the fast-timescale tracking errors to zero, we replace the estimates in the policy update \eqref{eq:d_pi_ent_decoup} by their corresponding values under the current policy to obtain the
slow-timescale dynamics
\[
\dot\pi_t^i(s)=\omega_s^i(t)\big(\pi_{\pi_t}^{i,\dagger}(s)-\pi_t^i(s)\big),
\qquad
\pi_\pi^{i,\dagger}(s):=\underline{\mathrm{br}}^{\tau/D^\pi(s)}
\big(Q_\pi^i(s,\cdot,\pi^{-i})\big),
\]
where the factors $\omega_s^i(t)$ account for different state-update frequencies (see more details in \Cref{subsec:slow_analysis} in the Appendix). Since the exact state-update frequencies are unknown, as suggested in \citep{ref:Leslie13}, we consider all such frequencies which results in the differential inclusion \eqref{eq:policy_diff_de} analyzed in \Cref{subsec:slow_analysis} in the Appendix.

To analyze this differential inclusion, we use the Lyapunov function
\[
\Lambda(\pi)=\max_{\bar\pi\in\Pi}\Big\{
\sum_{s_0\in\Scal}\big(\Phi_{\bar\pi}(s_0)-\Phi_\pi(s_0)\big)
+\tau\sum_{i,s}\big(H(\bar\pi^i(s))-H(\pi^i(s))\big)\Big\},
\]
which measures the gap between the sum of current aggregate potential plus entropy and the maximum of such quantity over all possible policies.
Differentiating $\Lambda$ along the differential inclusion gives the expression
\[
\frac{d}{dt}\Lambda(\pi_t)
=-\tau\sum_{i,s}\omega_s^i(t)\Big[
D_{\mathrm{KL}}\big(\pi_{\pi_t}^{i,\dagger}(s)\Vert\pi_t^i(s)\big)
+D_{\mathrm{KL}}\big(\pi_t^i(s)\Vert\pi_{\pi_t}^{i,\dagger}(s)\big)\Big]\leq0
\]
for almost every $t$. Since $\omega_s^i(t) >0$ and the Kullback--Leibler divergence is nonnegative and vanishes only when its two distributions coincide, we obtain that $\Lambda$ decreases strictly unless every player's policy at every state already equals its smoothed best response. We refer to the set of policies that satisfy this property as $\mathcal E$ in \Cref{lemma:DE_convergence} in the Appendix.

\Cref{thm:SlowConvergence} in the Appendix transfers this Lyapunov argument to the sampled policy iterates, provided that the set $\Lambda(\mathcal E)=\{y|\exists\pi\in\mathcal E \text{ s.t. }y=\Lambda(\pi)\}$ has empty interior. We verify this condition in \Cref{lemma:DE_convergence}(iii) by showing that $\Lambda$ is smooth on the set of policies with strictly positive action probabilities, and every policy in $\mathcal E$ is a critical point (which gives the required empty-interior property). Hence $\operatorname{dist}(\pi_k,\mathcal E)\to0$ almost surely.

Finally, a policy in $\mathcal E$, i.e., a policy that equals its smoothed best response at every state, maximizes the expected local $Q$-value plus entropy at each state for each player. Since the entropy lies between $0$ and $\log|\Acal^i|$, switching to any other policy can increase the expected $Q$-value by at most $\tau\log|\Acal^i|/D^\pi(s)$. \Cref{lemma:DE_convergence}(ii) uses the multi-agent performance difference lemma \citep[Lemma C.1]{ref:Leonardos21} to sum these local advantages along any deviating policy. The bounds $D^\pi(s)\geq1$ and $\sum_s d^{\bar\pi}(s\vert s_0)=1/(1-\gamma)$ then limit the gain from any unilateral policy change to $\tau\log|\Acal^i|/(1-\gamma)$, from every initial state. The stated bound on $\tau$ in \Cref{thm:main_decoup} makes this gain at most $\epsilon$ and proves the theorem.\footnote{{For ease of reading, we state the results for a common fixed smoothing parameter $\tau$ and common step-sizes across players. The argument can be extended by replacing the common numerator $\tau$ in $\tau_k^i(s)$ with player-specific base parameters $\tau_k^i\to\tau_\star^i>0$, provided $\tau_\star^i\leq\epsilon(1-\gamma)/\log|\Acal^i|$. It can also be extended to player-specific step sizes satisfying the analogous assumptions, with two-timescale separation and ratios bounded above and away from zero on each timescale.}}
\endgroup

\end{sketch}

\begin{remark}[Comparison with \citep{ref:Manxi23}]\label{rem:comparison}
\begingroup
Although both the algorithm in \citep{ref:Manxi23} and \Cref{alg:Decoup_alg} use local $Q$-estimates and a two-timescale asynchronous stochastic-approximation framework, the response maps and limiting guarantees differ. Specifically, \Cref{alg:Decoup_alg} uses a visitation-scaled smoothed best response, whereas the algorithm in \citep{ref:Manxi23} uses a $\theta$-greedy rule in which each player takes a uniformly random action with probability $\theta_i>0$.

As a consequence, the main theorem of \citep{ref:Manxi23} guarantees convergence to the potential super-level set
\[
\Pi_\epsilon^\star
:=\Big\{\pi\in\Pi:\Phi_\pi(\mu)\geq
\min_{\bar\pi\in\mathrm{NE}(\epsilon)}\Phi_{\bar\pi}(\mu)\Big\},
\]
where $\mathrm{NE}(\epsilon)$ is the set of $\epsilon$-approximate Nash equilibria and $\Phi_\pi(\mu):=\sum_{s_0}\mu(s_0)\Phi_\pi(s_0)$ for an initial distribution $\mu$ with full support. Convergence to approximate-Nash equilibria in \citep[Corollary 8]{ref:Manxi23} requires the additional assumption \citep[Assumption 7]{ref:Manxi23} that $\Pi_\epsilon^\star\subseteq\mathrm{NE}(\epsilon+h_\epsilon)$, where $h_\epsilon$ is continuous and non-decreasing with $\lim_{\epsilon\downarrow0}h_\epsilon=0$. In contrast, \Cref{thm:main_decoup} directly guarantees convergence to an approximate-Nash set, without such an additional condition.

To see why this distinction matters, consider a one-state, two-player game with actions $A,B$ and common stage payoff
\[
\begin{array}{c|cc}
 & A & B\\ \hline
A&1&0\\
B&0&1/2
\end{array}.
\]
The policy under which each player chooses $A$ with probability $1/3$ is a Nash equilibrium, with potential $1/[3(1-\gamma)]$. The profile under which player 1 always chooses $A$ and player 2 chooses $A$ with probability $1/3$ has the same potential, but player 2 gains $2/[3(1-\gamma)]$ by always choosing $A$. Hence this profile belongs to $\Pi_\epsilon^\star$ for every $\epsilon\geq0$, but its Nash gap remains bounded away from zero. The additional condition, $\Pi_\epsilon^\star\subseteq\mathrm{NE}(\epsilon+h_\epsilon)$, therefore fails for sufficiently small $\epsilon$. \footnote{ Note that this example distinguishes the two convergence guarantees; it does not assert that the algorithm in \citep{ref:Manxi23} converges to this particular profile.}

Moreover, the exploration-probability condition in \citep[Theorem 6 and Corollary 8]{ref:Manxi23} depends on the number of players, a state-visitation mismatch, and step-size-dependent quantities (as detailed in Appendix \ref{sec:numerical_parameters}). Our approximation guarantee instead depends only on $\tau$, the action set cardinalities, and $\gamma$. Finally, \Cref{as:spec_basic} allows sparse transition kernels, unlike the one-step-positivity condition in \citep[Assumption 4]{ref:Manxi23}.
\endgroup
\end{remark}

\section{Numerical Experiments}
\label{sec:numerics}

We compare the proposed decentralized Q-learning dynamic with the decentralized learning algorithm in \citep{ref:Manxi23} on the routing game used in \citep{ref:Manxi23}.
\paragraph{Routing Markov potential game.}
There are $N=4$ travelers and $L=2$ parallel links. The state is
$s=(s_1,s_2)\in\{0,1\}^2$, where $s_\ell=1$ means that link $\ell$ is unsafe and
$s_\ell=0$ means that it is safe. Each player chooses one link,
$a_i\in\{1,2\}$. Let $n_\ell(a) := \sum_{i=1}^N \mathbf 1\{a_i=\ell\}$ be the congestion on link~$\ell$. As in~\citep{ref:Manxi23}, all players receive the same stage payoff
\[
    r_i(s,a)=u(s,a)
    :=
    \sum_{\ell=1}^{2}
    n_\ell(a)\Bigl(b_\ell-(1+s_\ell)m_\ell n_\ell(a)\Bigr),
    \qquad i=1,\ldots,N ,
\]
where $b_\ell$ and $m_\ell$ are link dependent parameters. The transition of each link is conditionally independent given the current action
profile. Specifically,
\[
    \mathbb P(s^+_\ell=1\mid s,a)
    =
    \begin{cases}
        \lambda_1, & n_\ell(a)\ge T,\\
        \lambda_2, & n_\ell(a)<T.
    \end{cases}
\]
We use the parameters $N=4, L=2,T=2,\lambda_1=0.8,\lambda_2=0.2, (m_1,m_2)=(2,4),(b_1,b_2)=(9,16)$, and $\gamma=0.9$. The initial distribution used for evaluation is uniform over the four states. Since this is a common-interest Markov game, it is an exact Markov potential
game.

\paragraph{Evaluation metric.}
For a stationary joint policy $\pi$, the max Nash gap, defined as
\[
    \mathrm{Gap}(\pi)
    :=
    \max_{i\in[N]}\max_{s\in\mathcal S}
    \left[
        \max_{\bar\pi^i\in\Pi^i}
        V^i_{\bar\pi^i,\pi_{-i}}(s)
        -
        V^i_\pi(s)
    \right] ,
\]
captures the maximum benefit a player can derive from changing their current policy. Note that $\mathrm{Gap}(\pi)<\epsilon$ implies that $\pi$ is an $\epsilon$-approximate Nash equilibrium per \Cref{def:nash}.
In our simulations, the best-response value, $\max_{\bar\pi^i\in\Pi^i} V^i_{\bar\pi^i,\pi_{-i}}(s)$, is computed exactly {by solving} the Markov decision process that a player faces when opponents' policies are fixed and $V^i_\pi$ is computed by solving the Bellman equation which gives $V_\pi^i = \left(I - \gamma P_\pi\right)^{-1} r_\pi^i$ where $P_\pi$ is the state transition matrix with entries $P_{\pi}(\tilde{s}|s)= \sum_a\pi(s,a)p(\tilde s|s,a)$ and $r^i_\pi$ is the reward vector with entries $r^i_\pi(s)= \sum_a\pi(s,a)r^i(s,a)$.

For the algorithm in \citep{ref:Manxi23}, we distinguish between two policies. The
\emph{base policy} $\pi$ is the learned policy. The \emph{played policy} $\pi_\theta$
is the $\theta$-greedy policy used to choose actions,
\[
    \pi^i_{(\theta)}(s)
    =
    (1-\theta)\pi^i(s)+\theta\,\operatorname{Unif}(\mathcal A^i).
\]
This distinction is important because the persistent exploration used by the
algorithm can make the Nash gap of the played policy substantially larger than the one of the base
policy (this is visible for example in {\Cref{fig:routing-gap-main}}).

    \begin{figure}[t!]
    \begin{subfigure}[t]{0.495\linewidth}
        \centering
        \includegraphics[width=1\linewidth]{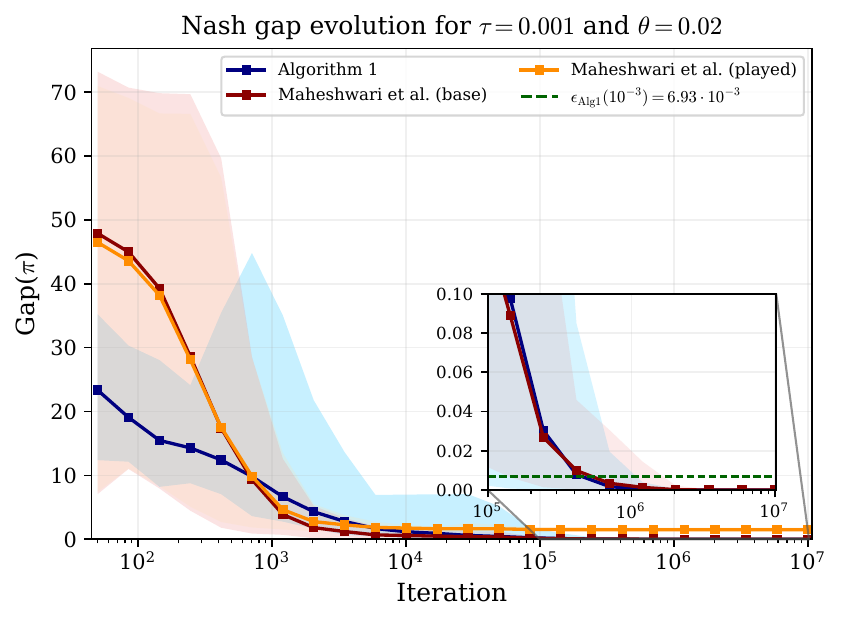}
        \caption{\textbf{Empirically tuned parameters.} }
        \label{fig:routing-gap-main}
    \end{subfigure}\hfill
    \begin{subfigure}[t]{0.499\linewidth}
        \centering
        \includegraphics[width=1\linewidth]{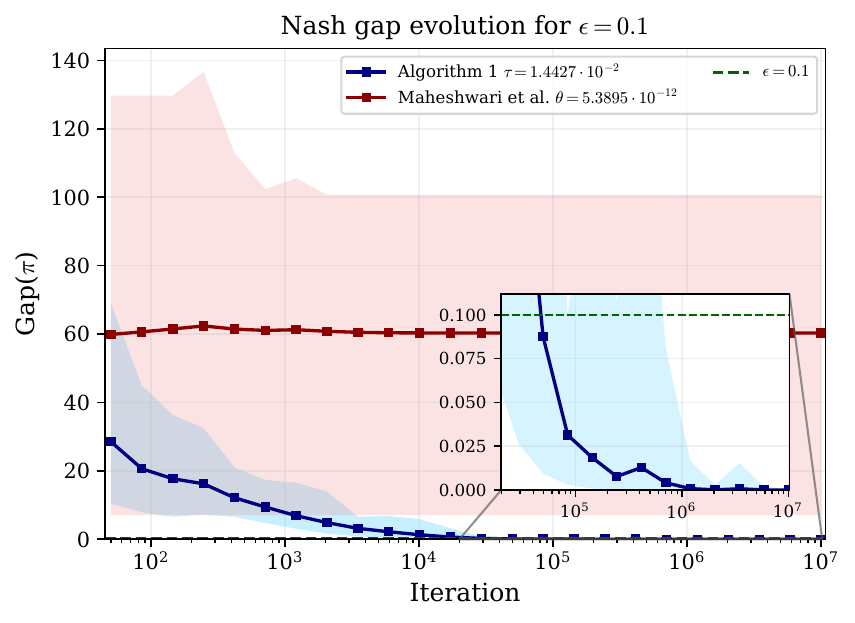}
        \caption{\textbf{Theoretically chosen parameters for $\epsilon=0.1$.} }
        \label{fig:routing-gap-eps01}
    \end{subfigure}
    \caption{\textbf{Nash-gap evolution on the routing game.} Curves show the mean and shaded regions the minimum and maximum over $20$ runs of $10^7$ iterations; dashed horizontal lines mark the indicated approximation levels. }
    \label{fig:routing-gap-experiments}
 \end{figure}

\paragraph{Parameters from grid search.}{Policies are initialized uniformly. We use polynomial step sizes $\alpha_m=a_Qm^{-c_Q},\beta_m=a_\pi m^{-c_\pi}$ for local visit counts $m=1,2,\ldots$, with $c_Q<c_\pi$. The parameters used in \Cref{fig:routing-gap-main}, reported below,  resulted from a grid search as discussed in \Cref{sec:numerical_parameters} in the Appendix:}
\begin{align*}
    &\text{Decentralized Q:}\qquad
    &&\tau=10^{-3},\quad
    a_Q=1,\quad
    a_\pi=0.5,\quad
    c_Q=0.55,\quad
    c_\pi=0.85,\\
    &\text{Maheshwari et al.:}\qquad
    &&\theta_i=0.02\ \ \forall i,\quad
    a_Q=1,\quad
    a_\pi=1,\quad
    c_Q=0.55,\quad
    c_\pi=0.9.
\end{align*}

{For $\tau=10^{-3}$, \Cref{thm:main_decoup} gives the approximation bound
$\epsilon_{\mathrm{Alg\,1}}=\tau\log 2/(1-\gamma)\simeq6.93\cdot10^{-3}$, as
computed in \Cref{sec:numerical_parameters} in the Appendix and shown by the dashed line in
\Cref{fig:routing-gap-main}. At $10^7$ iterations, the mean Nash gaps of Algorithm~1 and of the base policy of the algorithm from \citep{ref:Manxi23} are $1.78\cdot10^{-7}$ and $4.88\cdot10^{-7}$, respectively. All $20$ runs of Algorithm~1 satisfy the approximation bound $\epsilon_{\mathrm{Alg\,1}}=6.93\cdot10^{-3}$. The played policy of the algorithm from \citep{ref:Manxi23} has mean gap $1.49$, reflecting its persistent exploration.}
\vspace{-.6em}
\paragraph{{Parameters from the theoretical bounds.}}
\begingroup
In \Cref{fig:routing-gap-eps01}, we fix a target Nash gap of $\epsilon=0.1$. Algorithm~1 uses the temperature permitted by \Cref{thm:main_decoup}, $\tau=\epsilon(1-\gamma)/\log 2\simeq1.4427\cdot10^{-2}$, while the algorithm from \citep{ref:Manxi23} uses $\theta_i=5.3895\cdot10^{-12}$ for all $i\in[N]$. The latter is an optimistic upper bound on the exploration threshold in the potential super-level guarantee of \citep{ref:Manxi23}; it is not itself a certified choice. The derivations of $\tau$ and $\theta_i$ from the theoretical bounds are provided in \Cref{sec:numerical_parameters}. The remaining parameters are unchanged from \Cref{fig:routing-gap-main}.

With these parameters, all $20$ runs of Algorithm~1 reach a Nash gap below the target $\epsilon=0.1$ by $10^7$ iterations, with mean gap $1.17\cdot10^{-5}$ and maximum gap $2.33\cdot10^{-4}$. The base policy of the algorithm from \citep{ref:Manxi23} has mean gap $60.3$, and none of its $20$ runs reaches the target in $10^7$ iterations. This finite-horizon observation does not contradict the asymptotic theorem in \citep{ref:Manxi23}. It illustrates slow learning over the displayed horizon using exploration probabilities that allow at least as much exploration as any choice permitted by \citep[Theorem 6]{ref:Manxi23}.
\endgroup

\section{Conclusion}\label{sec:Conclusion}
We have proposed a decentralized $Q$-learning dynamic for learning in Markov potential games, and shown that it converges to approximate Nash equilibria. We leave some promising extensions as future work, which include: characterizing the convergence behavior in zero-sum Markov games to achieve game-agnostic convergence; extending the results to completely heterogeneous step-sizes and providing finite-time guarantees.

\bibliographystyle{plainnat}
\bibliography{mybib}

\appendix
\section*{Appendix}
In \Cref{sec:PerkinsSA} we review the theory of two-timescale asynchronous stochastic approximation from \citep{ref:Leslie13} and provide the proof of \Cref{thm:main_decoup}. In \Cref{sec:app_useful}, we provide auxiliary results used in our analysis.

\section{Proof of \Cref{thm:main_decoup}}\label{sec:PerkinsSA}
\subsection{The Two-Timescale Framework}\label{subsec:framework}

To establish convergence of \Cref{alg:Decoup_alg} we use the two-timescale asynchronous stochastic approximation framework from \citep{ref:Leslie13}. This is a general tool that has been previously used for the analysis of other learning dynamics in stochastic games, including fictitious-play dynamics in zero-sum stochastic games \citep{ref:Sayin20}, in identical-interest and zero-sum stochastic games \citep{ref:Baudin22}, in Markov potential games \citep{ref:Unlu26}, and logit-\(Q\) dynamics in stochastic teams \citep{ref:Unlu25}. Another use of this framework is in analyzing the decentralized algorithm in \citep{ref:Manxi23} for Markov potential games; see the introduction for a complete discussion of the differences of the dynamic we propose. The stochastic-approximation framework itself is therefore not the novel ingredient in our analysis. Rather, the main challenge is to verify that the process generated by \Cref{alg:Decoup_alg} can be expressed in this framework and that the required hypotheses hold in our setting. In particular, beyond the verification of technical assumptions (see \Cref{subsec:verification}), our main contribution is a convergence analysis for the slow timescale (see \Cref{subsec:slow_analysis}) via Lyapunov arguments.

For completeness, we start by recalling the two-timescale asynchronous stochastic approximation framework. We follow \citep{ref:Leslie13}, with the modifications discussed in footnotes \ref{fn:updated_indices} and \ref{fn:v}. Consider coupled processes $\{x_k\}_{k=1}^{\infty}$ and $\{y_k\}_{k=1}^{\infty}$ whose coordinates are indexed by finite sets $I$ and $J$, respectively. Hence $x_k\in\R^K$ and $y_k\in\R^L$ for all $k$, where $K:=|I|$ and $L:=|J|$. At stage $k$, the coordinates updated on the slow and fast timescales are denoted by $\bar{I}_k\in\bar{I}$ and $\bar{J}_k\in\bar{J}$, where $\bar{I}\subset 2^I$ and $\bar{J}\subset 2^J$ denote the sets of indices updated with positive probability. The associated componentwise counters are
\begin{align*}
\nu_k(i)  = \sum_{n=1}^{k}\mathds{1}_{(i\in\bar{I}_n)},\qquad \kappa_k(j) =
\sum_{n=1}^{k}\mathds{1}_{(j \in\bar{J}_n)}.
\end{align*}
With these counters, the two-timescale recursion takes the form
\begin{equation}
\begin{aligned}\label{eq:SA_Two_Init}
    x_{k+1}(i)&\in x_{k}(i)+\zeta_{\nu_{k+1}(i)}\mathds{1}_{(i\in \bar{I}_{k+1})}[F_i(x_{k},y_{k}) +V_{k+1}({i}) ],\quad\forall ~i\in [K],\\
    y_{k+1}(j)&\in y_{k}(j)+\gamma_{\kappa_{k+1}(j)}\mathds{1}_{(j\in \bar{J}_{k+1})}[G_j(x_{k},y_{k}) +U_{k+1}({j}) ],\quad\forall ~j\in [L],
\end{aligned}
\end{equation}
where $\{V_k \}_{k=0}^{\infty}$ and $\{U_k \}_{k=0}^{\infty}$ are martingale-difference noise processes on $\R^{K}$ and $\R^{L}$, respectively, $\{ \zeta_k \}_{k=0}^{\infty}$ and $\{\gamma_k\}_{k=0}^{\infty}$ are positive non-increasing step-size sequences, and \(F(\cdot,\cdot):\R^K\times\R^L\rightrightarrows\R^K\) and \(G(\cdot,\cdot):\R^K\times\R^L\rightrightarrows\R^L\) are set-valued maps. We write $F_i(x,y)$ and $G_j(x,y)$ for the coordinate maps, and $V_k(i)$ and $U_k(j)$ for the coordinates of the noise terms.

{Let $\bar H_k\in\bar H$, where $\bar H$ is finite, determine the sets of updated indices through $\bar I_k=\mathcal I(\bar H_k)$ and $\bar J_k=\mathcal J(\bar H_k)$, and set $z_k=(x_k,y_k)$.}\footnote{{In our setting, $\bar H_k=(s_k,a_k,s_{k+1})$ includes the sampled transition to the next state. We include $s_{k+1}$ because it is used in the update of the $Q$-estimates at stage $k$. For a fixed $z$, let $\mu_z(h)$ be the stationary probability of $h\in\bar H$ for the Markov chain as in condition \textbf{(iv)}. The stationary update probability of coordinate $i$ is $\sum_{h:i\in\mathcal I(h)}\mu_z(h)$, and similarly for each fast coordinate. Under condition \textbf{(iv)} of \Cref{thm:SlowConvergence}, these finite sums are positive and continuous in $z$; their minima on the compact set $C\times D$ are therefore positive. Thus the update-frequency arguments of \citep[Lemma~A.1 and Lemma~3.4]{ref:Leslie13} apply with these stationary update probabilities.}\label{fn:updated_indices}} We also define the filtration
\begin{align*}
{\mathcal{F}_k=\sigma(\mathcal F_0,\{\bar{H}_n , z_n , \nu_n(i) , \kappa_n(j) \}_{1\leq n\leq k, i\in I,j\in J} ).}
\end{align*}
For a positive integer $Z$ and $\eta>0$, define the set
\begin{align}
\Omega^{\eta}_{Z} := \{\mathrm{diag}(\omega(1),...,\omega(Z)): \omega(i)\in[\eta,1] ~\forall i=1,2,...,Z\}.
\end{align}

{The following result combines the stochastic-approximation results of \citet[Corollary~4.4 and Theorem~4.7]{ref:Leslie13}, formulated for single-valued maps, with the limit-set and Lyapunov results of \citet[Theorem~4.3 and Proposition~3.27]{ref:Benaim05}, incorporating the modifications discussed in footnotes \ref{fn:updated_indices} and \ref{fn:v}.}

\begin{theorem}[Slow-timescale convergence]\label{thm:SlowConvergence}
Consider the coupled process \eqref{eq:SA_Two_Init} and suppose the following hold.
\begin{itemize}
\myitem{\textbf{(i)}}\label{assm: A1_decentralized} There exist compact sets \(C \subset\R^K\) and \(D\subset\R^L\) such that \(x_k\in C\) and \(y_k\in D\) for all \(k\in\{0,1,...\}\).

\myitem{\textbf{(ii)}}\label{assm: A3} The step sizes satisfy:
    \begin{itemize}
         \item[(a)] \(\sum_{m}\zeta_{m}=\infty, \sum_m \gamma_{m}=\infty\), \(\lim_{m\ra\infty}\zeta_{m}=\lim_{m\ra\infty}\gamma_{m}=0\).
    \item[(b)] \(\sup_m \zeta_{\lfloor xm \rfloor}/\zeta_{m} < \infty\), \(\sup_m \gamma_{\lfloor xm \rfloor}/\gamma_{m} < \infty\) for all \(x\in (0,1)\), and $ \{ \zeta_m \}_{m=0}^{\infty},\{\gamma_m\}_{m=0}^{\infty} $ are non-increasing sequences.
    \item[(c)] \(\lim_{k\ra\infty}\zeta_{k}/\gamma_{k} = 0\).
    \end{itemize}

\myitem{\textbf{(iii)}}\label{assm: A4} The maps \(F(\cdot,\cdot)\) and \(G(\cdot,\cdot)\) {are singleton-valued on $C\times D$} and satisfy
    \begin{itemize}
    \item[(a)] \(F: C\times D \rightrightarrows \R^K\) is upper semi-continuous. For all \(y\in D\), \(F(x,y)\) is non-empty, convex and compact for all \(x\in C\), \(\sup_{v\in F(x,y)}\|v\|\leq c(1+\|x\|)\) for some constant \(c\) independent of \(x\), and \(F(\cdot,y): C\rightrightarrows\R^K\) is upper semi-continuous.
    \item[(b)] \(G: C\times D \rightrightarrows \R^L\) is upper semi-continuous. For every \(z\in C\times D\), \(G(z)\) is a non-empty, compact, convex subset of \(\R^L\), and \(\sup_{v\in G(z)}\|v\|\leq c(1+\|z\|)\) for some constant \(c\) independent of \(z\).
    \end{itemize}

\myitem{\textbf{(iv)}}\label{assm: A4_decentralized}
    \begin{itemize}
        \item[(a)]
        {\hspace{0pt}For every \(k\geq2\) and \(h_k\in\bar H\), almost surely,}
        \begin{align*}
            \Pr\lr{\bar H_k=h_k\mid\mathcal F_{k-1}}=\Pr\lr{\bar H_k=h_k\mid{\bar H_{k-1}, z_{k-1}}}.
        \end{align*}
        \item[(b)] For any \(z\in C\times D\) the transition probability
       \begin{align}\label{eq: TransitionReview_decentralized}
     &\mathcal{P}(z;h_k,h_{k-1}) := \Pr(\bar{H}_k=h_k|\bar{H}_{k-1}=h_{k-1},z_{k-1}=z)
       \end{align}
       forms an aperiodic, irreducible, positive recurrent Markov chain over \(\bar{H}\), and for every \(i\in [K]\) and \(j\in [L]\) there exist \(h,h'\in\bar{H}\) such that \({i\in\mathcal I(h)}\) and \({j\in\mathcal J(h')}\).
        \item[(c)] The map \(z\mapsto \mathcal{P}(z;h_k,h_{k-1})\) is Lipschitz.
    \end{itemize}
\myitem{\textbf{(v)}}\label{assm: A6}
For each \(k\geq 1\), define the rescaled asynchronous noise terms
\begin{align}
\widehat V_k(i)
&:=
\frac{\zeta_{\nu_k(i)}}{\zeta_k}\,
\mathds{1}_{(i\in\bar I_k)}\,V_k(i),
\qquad i\in I, \label{eq:hatV_def}\\
\widehat U_k(j)
&:=
\frac{\gamma_{\kappa_k(j)}}{\gamma_k}\,
\mathds{1}_{(j\in\bar J_k)}\,U_k(j),
\qquad j\in J. \label{eq:hatU_def}
\end{align}
Let \(\widehat V_k=(\widehat V_k(i))_{i\in I}\) and
\(\widehat U_k=(\widehat U_k(j))_{j\in J}\). The sequences
\(\{\widehat V_k\}_{k\geq 1}\) and \(\{\widehat U_k\}_{k\geq 1}\) are martingale-difference sequences with respect to \(\{\mathcal F_k\}_{k\geq 0}\).\footnote{{Perkins and Leslie impose a stronger noise hypothesis in Assumption~(B5)(a). In their two-timescale analysis, this hypothesis is used to obtain the vanishing-noise estimate in \citep[Lemma~4.2]{ref:Leslie13}. The same estimate holds under the less stringent condition \textbf{(v)} stated here.}\label{fn:v}}
Moreover, there exist \(c,c'\geq 2\) such that
\begin{align*}
\sum_{m=0}^{\infty}\zeta_m^{1+c/2}<\infty,\quad
\sum_{m=0}^{\infty}\gamma_m^{1+c'/2}<\infty,\quad
\sup_k\mathbb E\big[\|V_k\|^c\big]<\infty,\quad
\sup_k\mathbb E\big[\|U_k\|^{c'}\big]<\infty.
\end{align*}

\myitem{\textbf{(vi)}}\label{assm: A7} For all \(x\in C\) and every \(\eta\in(0,1]\) the differential inclusion
\begin{align*}
    \frac{d}{dt}{y}_t \in \Omega^{\eta}_{L}\cdot G(x,y_t)
\end{align*}
has a unique global attractor \(\Psi(x)\), where \(\Psi:\mathbb{R}^K\rightarrow\mathbb{R}^L\) is bounded, continuous and single valued.

\end{itemize}
\begingroup
Then $\|y_k-\Psi(x_k)\|\to0$ almost surely. Define $F^{\Psi}(x):=F(x,\Psi(x))$. Suppose, in addition, that there exist a closed set $\mathcal C\subset C$ and a continuous function $W:C\to\mathbb R$ such that $W(\mathcal C)$ has empty interior and, for every $\eta\in(0,1]$, every solution $x:[0,\infty)\to C$ of
\begin{align}\label{eq: app_slow_appendix}
    \dot{x}_t \in \Omega^{\eta}_{K}\cdot F^{\Psi}(x_t)
\end{align}
satisfies $W(x_t)\leq W(x_0)$ for all $t\geq0$, with strict inequality whenever $t>0$ and $x_0\notin\mathcal C$. Then $\operatorname{dist}(x_k,\mathcal C)\to0$ almost surely.
\endgroup
\end{theorem}
\begin{proof}
\begingroup
Conditions \textbf{(i)}--\textbf{(vi)} allow us to apply \citet[Corollary~4.4 and Theorem~4.7]{ref:Leslie13}. These results prove that, almost surely, $\|y_k-\Psi(x_k)\|\to0$ and the bounded slow interpolation $\bar x$ is an asymptotic pseudotrajectory of \eqref{eq: app_slow_appendix} for some $\eta\in(0,1]$ with limit set $L$ that is invariant and internally chain transitive (by \citet[Theorem~4.3 and Lemma~3.5]{ref:Benaim05}). The proof of \citet[Theorem~4.7]{ref:Leslie13} also shows that $\|\bar x(t)-x_{m(t)}\|\to0$, where $m(t)$ is the index of the last interpolation point before $t$. Together with the fact that $\bar x$ passes through every iterate (being by definition the interpolation of such iterates), this implies that $\bar x$ and $\{x_k\}$ have the same limit points. Their common limit set $L$ is thus a nonempty compact subset of $C$, since the iterates lie in the compact set $C$. We work on the probability-one event where the conclusions above hold.

The assumed inequalities make $W$ a Lyapunov function for $\mathcal C$ in the sense of \citet[Section~3.8]{ref:Benaim05}. Since $W(\mathcal C)$ has empty interior, \citet[Proposition~3.27]{ref:Benaim05} gives $L\subset\mathcal C$.

Finally, if $\operatorname{dist}(x_k,\mathcal C)$ did not tend to zero, there would exist $\varepsilon>0$ and a subsequence $x_{k_n}$ such that $\operatorname{dist}(x_{k_n},\mathcal C)\geq\varepsilon$. Compactness of $C$ gives a further subsequence $x_{k_{n_j}}\to p\in C$. Since $p$ is a limit point of the iterates, $p\in L\subset\mathcal C$. Thus $\varepsilon\leq\operatorname{dist}(x_{k_{n_j}},\mathcal C)\leq\|x_{k_{n_j}}-p\|\to0$, which is a contradiction. Therefore $\operatorname{dist}(x_k,\mathcal C)\to0$ almost surely.
\endgroup
\end{proof}
\subsection{Algorithm Reformulation}\label{subsec:reformulation}
We next express \Cref{alg:Decoup_alg} in the form \eqref{eq:SA_Two_Init}. To do so, we use, for each player $i\in[N]$, the Bellman operators of the Markov Decision Process (MDP) induced by fixing opponent policies to $\pi^{-i}$ and, for each state, $\bar s$, of an MDP in which the reward function is an indicator of the state, that is,
\begin{align}
   &\big[\bellman^{i}_\pi q^i \big](s,a^i) := r^i(s,a^i,\pi^{-i})  +\gamma \sum_{\tilde s}p(\tilde s|s,a^i,\pi^{-i}) \mathbb{E}_{\tilde{a}^i\sim\pi^i(\tilde s)}\big[q^i(\tilde s,\tilde{a}^i ) \big],\label{eq: Bellman_decoup}\\
    &\big[\mathcal{D}^{i,\bar{s}}_\pi d^{i,\bar{s}}\big](s,a^i) := \mathds{1}_{(s=\bar{s})}  +\gamma \sum_{\tilde s}p(\tilde s|s,a^i,\pi^{-i}) \mathbb{E}_{\tilde{a}^i\sim\pi^i(\tilde s)}\big[d^{i,\bar{s}}(\tilde s,\tilde a^i) \big],\label{eq: Bellman_state}\qquad\forall \bar{s},
\end{align}
where
\[
\begin{aligned}
r^i(s,a^i,\pi^{-i}) &:= \sum_{a^{-i}}\pi^{-i}(s,a^{-i})r^i(s,a^i,a^{-i})\quad\text{and}\\
p(s'|s,a^i,\pi^{-i}) &:= \sum_{a^{-i}}\pi^{-i}(s,a^{-i})p(s'|s,a^i,a^{-i}).
\end{aligned}
\]
We also define the approximate operators
\begin{align}
&\big[\widetilde{\mathcal{T}}^{i}_{\pi,(a^{-i},\tilde{s})} q^i\big](s,a^i) :=  r^i(s,a^i,a^{-i}) +\gamma \mathbb{E}_{\tilde{a}^i\sim\pi^i(\tilde{s})}\big[q^i(\tilde{s},\tilde  {a}^i ) \big],\label{eq: Bellman_decoup_est}\\
&\big[\widetilde{\mathcal{D}}^{i,\bar{s}}_{\pi,(\tilde{s})} d^{i,\bar{s}}\big](s,a^i) :=  \mathds{1}_{(s=\bar{s})} +\gamma \mathbb{E}_{\tilde{a}^i\sim\pi^i(\tilde{s})}\big[ d^{i,\bar{s}}(\tilde s,\tilde a^i) \big], \quad \forall \bar{s}
\end{align}
so that the $Q$ and $d$ update in \Cref{alg:Decoup_alg} reads
\begin{align}
    \begin{bmatrix}
q^i_{k}(s,a^i)\!\\
\hat d^i_k(s,a^i)\!
\end{bmatrix} \!\!&=\! \!\begin{bmatrix}
q^i_{k-1}(s,a^i)\!\\
\hat d^i_{k-1}(s,a^i)\!
\end{bmatrix}\!\!+\! \alpha_{ \#_k(s,a^i)}\!\mathds{1}_{((s,a^i) = (s,a^i)_{k})\!}\!\!\begin{bmatrix}
\!\big[\widetilde{\mathcal{T}}^{i }_{\pi_{k-1},(a^{-i}_k,s_{k+1})} q^i_{k-1}\big]\!(s,a^i) \! - \!   q^{i}_{k-1}(s,a^i) \\
\!\big[\widetilde{\mathcal{D}}^{i}_{\pi_{k-1},(s_{k+1})} \hat d^i_{k-1}\big]    \!(s,a^i) \! - \!   \hat d^i_{k-1}(s,a^i)
\end{bmatrix} ,
\end{align}
where $\hat d^i_{k-1}(s,a^i)$ and $\big[\widetilde{\mathcal{D}}^{i}_{\pi_{k-1},(s_{k+1})} \hat d^i_{k-1}\big](s,a^i)$ denote the vectors with entries $\hat d^{i,\bar{s}}_{k-1}(s,a^i)$ and $\big[\widetilde{\mathcal{D}}^{i,\bar{s}}_{\pi_{k-1},(s_{k+1})} \hat d^{i,\bar{s}}_{k-1}\big](s,a^i)$, respectively, for all $\bar{s}\in\Scal$.

In our analysis we will use the actual Bellman operators $\mathcal{T}$ and $\mathcal{D}$ instead of $\widetilde{\mathcal{T}}$ and $\widetilde{\mathcal{D}}$; hence we define the errors
\begin{align}
\tilde{M}^i_{k}(s,a^i) &: = \begin{cases}
    \big[\widetilde{\mathcal{T}}^{i }_{\pi_{k-1},(a^{-i}_k,s_{k+1})} q^i_{k-1}\big](s,a^i) - \big[\bellman^{i }_{\pi_{k-1}} q^i_{k-1}\big](s,a^i)\hspace{0.15cm} \text{if }(s,a^i)=(s_{k},a^i_{k})\\
    \quad 0 \hspace{6.93cm}\text{otherwise}
\end{cases} \label{eq:Mart_decoup}\\
M_k^{i,\bar{s}}(s,a^i) &:= \begin{cases}
    \big[\widetilde{\mathcal{D}}^{i,\bar{s}}_{\pi_{k-1},(s_{k+1})} \hat d^{i,\bar{s}}_{k-1}\big](s,a^i)  - \big[{\mathcal{D}}^{i,\bar{s}}_{\pi_{k-1} } \hat d^{i,\bar{s}}_{k-1}\big](s,a^i)\hspace{0.15cm} \text{if }(s,a^i)=(s_{k},a^i_{k})\\
    \quad 0 \hspace{7.2cm}\text{otherwise}
\end{cases}\label{eq:Mart_state}.
\end{align}
With these definitions, the updates of \Cref{alg:Decoup_alg} become
\begin{align}\label{eq:updates_decoup}
\pi^i_{k}(s)  &= \pi^i_{k-1}(s)+ \beta_{\#_ks} \mathds{1}_{(s = s_{k})}\Big(  \underline{\mathrm{br}}^{ \tau^i_{k-1}(s)}\big( q^{i}_{k-1}(s,\cdot)\big)   - \pi^i_{k-1}(s)  \Big),\\
\begin{bmatrix}\label{eq:updates_decoup2}
\!q^i_{k}(s,a^i)\!\\
\!\hat d^i_k(s,a^i)\!
\end{bmatrix} \!\!&=\! \!\begin{bmatrix}
\!q^i_{k-1}(s,a^i)\!\\
\!\hat d^i_{k-1}(s,a^i)\!
\end{bmatrix}\!\!+\! \alpha_{ \#_k(s,a^i)}\!\mathds{1}_{((s,a^i) = (s,a^i)_{k})\!}\!\!\begin{bmatrix}
\!\big[\!\mathcal{T}^{i }_{ \pi _{k-1}} \!q^{i}_{k-1}\big]\!(s,a^i) \! - \!   q^{i}_{k-1}(s,a^i) \!+\! \tilde{M}^i_{k}(s,a^i)\!\\
\!\big[\!\mathcal{D}^{i}_{\pi_{k-1} } \!\hat d^i_{k-1}\big]    \!(s,a^i) \! - \!   \hat d^i_{k-1}(s,a^i) \!+\! M^i_{k}(s,a^i)\!
\end{bmatrix},
\end{align}
where $M^i_{k}(s,a^i)$ denotes the vector with entries $M^{i,\bar{s}}_k(s,a^i)$ for $\bar{s}\in\Scal$, $\pi^i_{k}(s)$ denotes the vector with entries $\pi^i_{k}(s,a^i)$ for $a^i\in\Acal^i$, and {$\tau^i_{k }(s) := \frac{\tau}{\widehat D^i_{k}(s)}$ where $\widehat D^i_{k}(s):=\sum_{s_0\in\Scal}\hat d^i_k(s\vert s_0)$ and $\hat d^i_{k }(s\vert s_0):=\sum_{a^i}\pi^i_k(s_0,a^i)\hat d^{i,s}_{k }(s_0,a^i)$.}
\Cref{alg:Decoup_alg} as written in \eqref{eq:updates_decoup}-\eqref{eq:updates_decoup2} coincides with \eqref{eq:SA_Two_Init} upon setting $x={\pi}$, $y=\begin{bmatrix}q\\\hat{d}
\end{bmatrix}$, $\zeta=\beta$, $\gamma=\alpha$, $\nu_k(i,s,a^i)=\#_ks$, $\kappa_k(i,s,a^i,\bar{s})=\#_k(s,a^i)$, $F$ and $G$ as
\begin{align}
&{F_{(i,s)}(\pi,[q,\hat d]^T) :=\underline{\mathrm{br}}^{\tau/\widehat D^i(s)}\big( q^{i}(s,\cdot)\big)   -  \pi^i(s)},\label{eq:F_decoup}\\
&G_{(i,s,a^i)}(\pi, [q,\hat d]^T) := \begin{bmatrix}\big[\bellman^{i}_{ \pi } q^{i}\big](s,a^i)  -    q^{i}(s,a^i)\\
\big[\mathcal{D}^{i}_{\pi  } \hat d^i\big] (s,a^i)  \! -    \hat d^i (s,a^i)
\end{bmatrix} \label{eq:G_decoup},
\end{align}
{ where $\widehat D^i(s):=\sum_{s_0\in\Scal}\hat d^i(s\vert s_0)$, $ \hat d^i(s\vert s_0):=\sum_{a^i}\pi^i(s_0,a^i)\hat d^{i,s}_{ }(s_0,a^i)$}, $U=\begin{bmatrix}\tilde{M}\\ M \end{bmatrix}$, and $V=0$.

Note that the policy is updated at the visited state for all players and actions whereas the $Q$-function and state visitation frequency estimates are updated for each player at the visited state-local action. Hence,  we can define the set of possibly updated elements for $Q$-function and state visitation $d$ updates as $\bar{J}:=\big\{\{(i,s,a^i),(i,s,a^i,\bar{s})\}_{i\in[N],\bar{s}\in\Scal}:s\in\Scal,a\in\Acal \big\} $, and for policy belief updates as $\bar{I}= \big\{\{( i,s,a^i)\}_{a^i\in\Acal^i,i\in[N] }:s\in\Scal \big\}$. {We set $\bar H_k=(s_k,a_k,s_{k+1})\in\bar H:=\{(s,a,s'):p(s'\mid s,a)>0\}$, with $\mathcal J(\bar H_k)=\bar J_k=\{(i,s_k,a_k^i)_{i\in[N]},(i,s_k,a_k^i,\bar s)_{i\in[N],\bar s\in\Scal}\}$ and $\mathcal I(\bar H_k)=\bar I_k=\{(i,s_k,a^i)_{a^i\in\Acal^i,i\in[N]}\}$. The first two entries in $\bar H_k$ determine the updated coordinates, and the third is the next state used in the $Q$-update.} Note that with a slight abuse of notation we use $a^i$ to both denote the index associated with action $a^i$ and the canonical vector corresponding to playing the pure strategy $a^i$.

{With the notation introduced above we use $\mathcal F_0=\sigma(z_0,s_1)$ and $\mathcal F_k=\sigma(z_0,s_1,\{a_m,s_{m+1}\}_{1\leq m\leq k})$.} Note that both $\{\tilde{M}_k \}_{k}$, and $\{ M_k \}_{k}$ are martingale difference sequences under this filtration since they satisfy $\mathbb{E}[\tilde{M}_k|\mathcal{F}_{k-1}]=\mathbf{0}$, and $\mathbb{E}[ M_k|\mathcal{F}_{k-1}]=\mathbf{0}$. We explicitly show that $\mathbb{E}[\tilde{M}_k|\mathcal{F}_{k-1}]=\mathbf{0}$; $\mathbb{E}[ M_k|\mathcal{F}_{k-1}]=\mathbf{0}$ follows from similar reasoning. \begingroup
Since $s_k$, $\pi_{k-1}$, $q_{k-1}$, and $\hat d_{k-1}$ are
$\mathcal F_{k-1}$-measurable, and players choose their actions
independently, we have
\[
\mathbb P(a_k=a,s_{k+1}=\tilde s\mid\mathcal F_{k-1})
=
p(\tilde s\mid s_k,a)\prod_{j\in[N]}\pi^j_{k-1}(s_k,a^j)\,
.
\]
Thus, for every $i\in[N]$ and
$(s,a^i)\in\Scal\times\Acal^i$, \eqref{eq:Mart_decoup} gives
\begin{align*}
&\mathbb E[\tilde M_k^i(s,a^i)\mid\mathcal F_{k-1}]\\
&=\mathds{1}_{\{s_k=s\}}\pi^i_{k-1}(s,a^i)\,
\mathbb E_{a^{-i}\sim\pi^{-i}_{k-1}(s)}
\mathbb E_{\tilde s\sim p(\cdot\mid s,a^i,a^{-i})}
\Big[
\big[\widetilde{\mathcal T}^{i}_{\pi_{k-1},(a^{-i},\tilde s)}
q^i_{k-1}\big](s,a^i)
\\
&\hspace{4cm}-
\big[\bellman^{i}_{\pi_{k-1}}q^i_{k-1}\big](s,a^i)
\Big]
=0.
\end{align*}
The last equality follows because the expectation over the opponent actions and the next state is precisely the
expected Bellman operator in \eqref{eq: Bellman_decoup}, by the
definition of the sampled operator in \eqref{eq: Bellman_decoup_est}.
The same calculation using the visitation operators gives
$\mathbb E[M_k\mid\mathcal F_{k-1}]=\mathbf0$.
Both noise sequences are $\mathcal F_k$-measurable by construction
and bounded by the estimates in the verification of condition
\textbf{(i)} below, so they are martingale-difference sequences.
\endgroup

\subsection{Assumption Verifications}\label{subsec:verification}
We now verify conditions \textbf{(i)}--\textbf{(vi)} of \Cref{thm:SlowConvergence} for the reformulation above.
\begin{enumerate}[leftmargin=0.7cm]
\myitem{\textbf{(i)}}
\begin{proof}
Let
\begin{align}
{\underline{\pi}:=\min_{i\in[N]}\frac{1}{|\Acal^i|}\exp\Big(\frac{-|\Scal|\bar r}{\tau(1-\gamma)^2}\Big)>0,}\qquad \bar r:=\max_{i,s,a}r^i(s,a),
\end{align}
and define
\begin{align}
C:=\Big\{\pi\in\Pi:\pi^i(s,a^i)\geq \underline{\pi}\ \text{for all }i\in[N],\, s\in\Scal,\, a^i\in\Acal^i\Big\}.
\end{align}
Because each coordinate is constrained to lie in the compact interval $[\underline{\pi},1]$ and each $\pi^i(s)$ belongs to the simplex, $C$ is compact. Moreover, $C$ consists entirely of policies that assign positive probability to every action. For the fast-timescale variables, define
\begin{align}
D:=\Big\{\begin{bmatrix}q\\ \hat d\end{bmatrix}: 0\leq q^i(s,a^i)\leq \frac{\bar r}{1-\gamma},\ \ 0\leq \hat d^{i,\bar s}(s,a^i)\leq \frac{1}{1-\gamma}\ \text{for all }i,s,a^i,\bar s\Big\},
\end{align}
which is also compact.

It remains to show that the iterates stay in \(C\times D\). At initialization, \Cref{alg:Decoup_alg} gives \(y_0=(q_0,\hat d_0)\in D\). Moreover, \(\pi^i_0(s,a^i)=1/|A^i|\) and therefore \(\pi_0\in C\). Now suppose that, for some \(k\geq 1\), the iterates at time \(k-1\) satisfy $({q}_{k-1},\hat{d}_{k-1})\in D$ and $\pi_{k-1}\in C$.

We first show that the bounds defining \(D\) are preserved. Consider the \(q\)-update. If
\((s,a^i)\neq (s_k,a^i_k)\), then \(q^i_k(s,a^i)=q^i_{k-1}(s,a^i)\), so the induction hypothesis
already gives the desired bound. If \((s,a^i)=(s_k,a^i_k)\), then the update can be written as
\begin{equation}
q^i_k(s_k,a^i_k)
=
(1-\alpha_{\#_k(s_k,a^i_k)})q^i_{k-1}(s_k,a^i_k)
+
\alpha_{\#_k(s_k,a^i_k)} q^i_+,\label{eq:temp_q_update}
\end{equation}
where
\[
q^i_+
=
r^i_k
+
\gamma
\sum_{\tilde a^i\in A^i}
\pi^i_{k-1}(s_{k+1},\tilde a^i)
q^i_{k-1}(s_{k+1},\tilde a^i).
\]
By the reward bound \(0\leq r^i_k\leq \bar r\) and the induction hypothesis,
\[
0\leq q^i_+
\leq
\bar r+\gamma \frac{\bar r}{1-\gamma}
=
\frac{\bar r}{1-\gamma}.
\]
Since \(\alpha_m\in(0,1]\), the update in \eqref{eq:temp_q_update} is a convex combination of two numbers in
\([0,\frac{\bar r}{1-\gamma}]\). Hence \(q^i_k(s_k,a^i_k)\in[0,\frac{\bar r}{1-\gamma}]\). Thus, $0\leq q^i_k(s,a^i)\leq \frac{\bar r}{1-\gamma}$ for every \(i,s,a^i\). The argument for the \(\hat d\)-update is identical. If \((s,a^i)\neq(s_k,a^i_k)\), the coordinate is
unchanged. If \((s,a^i)=(s_k,a^i_k)\), then for each \(\bar s\in S\),
\begin{equation}
\hat d^{i,\bar s}_k(s_k,a^i_k)
=
(1-\alpha_{\#_k(s_k,a^i_k)})\hat d^{i,\bar s}_{k-1}(s_k,a^i_k)
+
\alpha_{\#_k(s_k,a^i_k)} \hat d^{i,\bar s}_+,\label{eq:temp_d_update}
\end{equation}
where
\[
\hat d^{i,\bar s}_+
=
\mathds{1}_{(s_k=\bar s)}
+
\gamma
\sum_{\tilde a^i\in A^i}
\pi^i_{k-1}(s_{k+1},\tilde a^i)
\hat d^{i,\bar s}_{k-1}(s_{k+1},\tilde a^i).
\]
Using \(0\leq \mathds{1}_{(s_k=\bar s)}\leq 1\) and the induction hypothesis,
\[
0\leq \hat d^{i,\bar s}_+
\leq
1+\gamma \frac{1}{1-\gamma}
=
\frac{1}{1-\gamma}.
\]
Again, because \(\alpha_m\in(0,1]\), the update in \eqref{eq:temp_d_update} is a convex combination of two elements of
\([0,\frac{1}{1-\gamma}]\). Therefore $0\leq \hat d^{i,\bar s}_k(s,a^i)\leq \frac{1}{1-\gamma}$ for all \(i,s,a^i,\bar s\). This proves \(y_k=(q_k,\hat d_k)\in D\).

It remains to verify that the policy iterates stay in \(C\). First note that every coordinate of the smoothed best response satisfies
\begin{align}
    \Big[\underline{\mathrm{br}}^{ \tau^i_{k-1 }(s)}\big( q^{i}_{k -1}(s,\cdot)\big)\Big]_{a^i} = \frac{\exp\Big(\overbrace{\frac{1}{\tau^i_{k-1}(s)}q^i_{k-1}(s,a^i)}^{\geq0}\Big)}{\sum_{\bar{a}^i}\exp\Big(\frac{1}{\tau^i_{k-1}(s)}\underbrace{q^i_{k-1}(s,\bar a^i)}_{\leq \bar{r}/(1-\gamma)}\Big)}
    &\geq \frac{1}{|\Acal^i|}\exp\Big(\frac{-\bar{r}}{(1-\gamma)\tau^i_{k-1}(s)}\Big) \nonumber\\
    &{\geq   \frac{1}{|\Acal^i|}\exp\Big(\frac{-|\Scal|\bar{r}}{\tau(1-\gamma)^2 }\Big)}\nonumber
\end{align}
{since $q^i_{k-1}(s,a^i)\in[0,\frac{\bar r}{1-\gamma}]$, $\tau^i_{k-1}(s)=\tau/\widehat D^i_{k-1}(s)$, and $\widehat D^i_{k-1}(s)\in[0, \frac{|\Scal|}{1-\gamma}]$ because each $\hat d^i_{k-1}(s\vert s_0)$ is a convex combination of terms in $[0,\frac{1}{1-\gamma}]$.} In the policy update, if \(s\neq s_k\), then \(\pi^i_k(s)=\pi^i_{k-1}(s)\), so the lower bound is preserved by the
induction hypothesis. If \(s=s_k\), then
\[
\pi^i_k(s)
=
(1-\beta_{\#_k(s)})\pi^i_{k-1}(s)
+
\beta_{\#_k(s)} \underline{\mathrm{br}}^{ \tau^i_{k-1 }(s)}\big( q^{i}_{k-1 }(s,\cdot)\big),
\]
which is a convex combination of two probability vectors whose coordinates are all at least
\(\underline \pi\). Hence \(\pi^i_k(s,a^i)\geq \underline \pi\) for every \(a^i\in A^i\), and
\(\pi^i_k(s)\in\Delta(A^i)\). Therefore \(\pi_k\in C\). By induction, \(x_k=\pi_k\in C\) and \(y_k=(q_k,\hat d_k)\in D\) for all \(k\geq 0\).

\end{proof}

\myitem{\textbf{(ii)}}
\begin{proof}
This assumption follows directly from Assumption \ref{as:stepsize} upon noting that in our context $\zeta=\beta$, $\gamma=\alpha$, and $\frac{\zeta}{\gamma}=\frac{\beta}{\alpha}\rightarrow0$.
\end{proof}

\myitem{\textbf{(iii)}}
\begin{proof}

\begin{itemize}

\item[(a)] {$F$ as defined in \eqref{eq:F_decoup} is single valued. Recall that, for every \(i\in[N]\) and \(s,s_0\in\Scal\),
\begin{align}
\hat d^i(s\vert s_0)
&:=
\sum_{\bar a^i\in\Acal^i}
\pi^i(s_0,\bar a^i)\hat d^{i,s}(s_0,\bar a^i),
\label{eq:generic_d_hat_state_decoup}
\end{align}
and define $\widehat D^i(s):=\sum_{s_0\in\Scal}\hat d^i(s\vert s_0)$, which is continuous in $(\pi,\hat d)$. We write \(F\) using the softmax representation of the smoothed best-response term for every $i\in[N]$ and $(s,a^i)\in\Scal\times\Acal^i$ as
\begin{align}
\Big[F_{(i,s)}(\pi,[q,\hat d]^T)\Big]_{a^i}
&=
\frac{
\exp\big(\widehat D^i(s)q^i(s,a^i)/\tau\big)
}{
\sum_{\bar a^i\in\Acal^i}
\exp\big(\widehat D^i(s)q^i(s,\bar a^i)/\tau\big)
}
-\pi^i(s,a^i) .
\label{eq:F_softmax_continuous_form_decoup}
\end{align}
Since $\widehat D^i(s)$ is continuous with respect to $(\pi,\hat d)$ for all $s\in\Scal$, the numerator in \eqref{eq:F_softmax_continuous_form_decoup} is continuous in \((\pi,q,\hat d)\), and the denominator is a finite sum of strictly positive continuous functions. Hence the denominator is strictly positive everywhere on \(C\times D\), and \(F\) is continuous on \(C\times D\).} Since \(F\) is single valued, continuity implies upper semi-continuity. Moreover, for each \((\pi,q,\hat d)\), \(F(\pi,[q,\hat d]^T)\) is a singleton and is therefore non-empty, compact, and convex. In addition,
\begin{align}
\sup_{v\in F(x,y)} \|v\|_{\infty}
&=
\|F(\pi, q, \hat{d} ) \|_\infty
\leq 1 + \|\pi\|_{\infty}
\leq 2,
\label{eq:F_bound}
\end{align}
which gives the required linear-growth bound.

\item[(b)] $G$ as defined in \eqref{eq:G_decoup} is also single valued. Its first block is
\begin{align*}
r^i(s,a^i,\pi^{-i})  +\gamma \sum_{\tilde s}p(\tilde s|s,a^i,\pi^{-i}) \mathbb{E}_{\tilde{a}^i\sim\pi^i(\tilde s)}\big[q^i(\tilde s,\tilde{a}^i )\big] - q^i(s,a^i),
\end{align*}
which is jointly continuous in $(\pi,q,\hat d)$ because it is composed of a term multilinear in \(\pi\), a multilinear term in \((\pi,q)\), and a term linear in \(q\). Each coordinate of the $\hat d$-update has the form
\begin{align*}
\mathds{1}_{(s=\bar{s})}  +\gamma \sum_{\tilde s}p(\tilde s|s,a^i,\pi^{-i}) \mathbb{E}_{\tilde{a}^i\sim\pi^i(\tilde s)}\big[\hat d^{i,\bar{s}} (\tilde s,\tilde{a}^i)\big] - \hat d^{i,\bar s}(s,a^i),
\end{align*}
which is likewise jointly continuous. Hence \(G\) is a single valued continuous function and therefore upper semi-continuous. Finally,
\begin{align}
\left\| G\Big(\pi, [q,\hat d]^T\Big)\right\|_{\infty} \leq \max(\bar{r},1)  + \left\|[q,\hat d]^T \right\|_{\infty}(1+\gamma)  \leq c \Big(1+\left\|[q,\hat d]^T\right\|_{\infty}\Big),
\end{align}
with \(c = \max\{ \bar{r}, 1+\gamma\}\).
\end{itemize}
\end{proof}

\myitem{\textbf{(iv)}}
\begin{proof}
\begingroup
{For $k\geq2$, conditional} on $\mathcal F_{k-1}$, the current state $s_k$ is the last component of $\bar H_{k-1}$, the action is drawn from $\pi_{k-1}(s_k)$, and the next state is drawn from the transition kernel. Hence, for $h=(s,a,s')$, $\tilde h=(\tilde s,\tilde a,\tilde s')$, and $z=(\pi,[q,\hat d]^T)$, the transition law in condition \textbf{(iv)} is
\begin{equation}\label{eq:augmented_driver_kernel}
\mathcal P(z;\tilde h,h)
=\mathds{1}_{\{\tilde s=s'\}}\pi(\tilde s,\tilde a)p(\tilde s'\mid\tilde s,\tilde a),
\qquad \pi(\tilde s,\tilde a):=\prod_{i\in[N]}\pi^i(\tilde s,\tilde a^i).
\end{equation}
The transition probabilities in \eqref{eq:augmented_driver_kernel} depend on the past only through $(\bar H_{k-1},z_{k-1})$, which verifies condition (a). To verify (b), first define the state-action transition kernel for a fixed policy,
\begin{equation}\label{eq:state_trans_h_decentralized}
K_\pi((s,a),(\tilde s,\tilde a)):=p(\tilde s\mid s,a)\pi(\tilde s,\tilde a).
\end{equation}
Every $\pi\in C$ has full support, so \Cref{lem:MC_ergodic} implies that the finite-state kernel
$K_\pi$ is irreducible and aperiodic. Hence $K_\pi^m$ has strictly positive entries for all sufficiently large $m$.
Then, we can characterize the state transition kernel it induces as $P_\pi(\tilde s\mid s):=\sum_a\pi(s,a)p(\tilde s\mid s,a)$. For every $m\geq1$, by averaging over the initial action and summing over the final action we can write
\begin{equation}
    P_\pi^m(\tilde s\mid s)
=
\sum_{a\in\Acal}\pi(s,a)
\sum_{\tilde a\in\Acal}
K_\pi^m\big((s,a),(\tilde s,\tilde a)\big).
\end{equation}
Thus $P_\pi^m$ also has strictly positive entries for all sufficiently large $m$.

Now, write $\mathcal P_\pi(\tilde h\mid h):=\mathcal P(z;\tilde h,h)$. For $m\geq1$, summing over the intermediate actions and states, we get
\begin{equation}\label{eq:transition_triple_power}
\mathcal P_\pi^m\big((\tilde s,\tilde a,\tilde s')\mid(s,a,s')\big)
=P_\pi^{m-1}(\tilde s\mid s')\pi(\tilde s,\tilde a)p(\tilde s'\mid\tilde s,\tilde a).
\end{equation}
The last two factors are positive for every admissible state-action-state triple; hence sufficiently high powers of $\mathcal P_\pi$ are strictly positive on $\bar H$, proving irreducibility and aperiodicity. Since every state-action pair has an outgoing transition, the update sets cover every policy, $Q$-estimate, and visitation-estimate coordinate. Finally, \eqref{eq:augmented_driver_kernel} is multilinear in $\pi$, with bounded first derivatives on the compact set $C$, and is independent of $q$ and $\hat d$. It is therefore Lipschitz in $z$ on $C\times D$, which verifies condition (c).
\endgroup
\end{proof}
\myitem{\textbf{(v)}}
\begin{proof}
For the slow timescale, \(V_k=0\). Hence \(\widehat V_k=0\) for every \(k\), and therefore
\begin{align*}
\mathbb{E}\big[\widehat V_k\mid \mathcal F_{k-1}\big]=\mathbf 0 .
\end{align*}

Next, for the fast timescale, fix any fast coordinate \(j\in J\). By the definition \eqref{eq:hatU_def},
\begin{align}
\widehat U_k(j)
=
\frac{\gamma_{\kappa_k(j)}}{\gamma_k}\,
\mathds{1}_{(j\in\bar J_k)}\,U_k(j).
\end{align}
On the event \(\{j\in\bar J_k\}\), the local counter increases by one, so
\(\kappa_k(j)=\kappa_{k-1}(j)+1\). On the complementary event the indicator is zero. Hence, we can identically write
\begin{align}
\widehat U_k(j)
=
\frac{\gamma_{\kappa_{k-1}(j)+1}}{\gamma_k}\,
\mathds{1}_{(j\in\bar J_k)}\,U_k(j). \label{eq:hatU_predictable_rewrite}
\end{align}
Since \(\kappa_{k-1}(j)\) is included in
\(\mathcal F_{k-1}\), taking the conditional expectation with respect to $\mathcal F_{k-1}$ yields
\begin{align}
\mathbb{E}\big[\widehat U_k(j)\mid \mathcal F_{k-1}\big]
&=
\frac{\gamma_{\kappa_{k-1}(j)+1}}{\gamma_k}\,
\mathbb{E}\big[
\mathds{1}_{(j\in\bar J_k)}U_k(j)
\mid \mathcal F_{k-1}
\big].
\end{align}
By the definitions \eqref{eq:Mart_decoup} and \eqref{eq:Mart_state}, the noise in the fast time-scale \(U_k\) is supported only on the coordinates in \(\bar J_k\). Thus
\[
\mathds{1}_{(j\in\bar J_k)}U_k(j)=U_k(j).
\]
The martingale-difference property of \(U_k\) was established at the end of
\Cref{subsec:reformulation}. Hence
\begin{align}
\mathbb{E}\big[\widehat U_k(j)\mid \mathcal F_{k-1}\big]
=
\frac{\gamma_{\kappa_{k-1}(j)+1}}{\gamma_k}\,
\mathbb{E}\big[
U_k(j)
\mid \mathcal F_{k-1}
\big]
=0.
\end{align}
Since \(j\in J\) was arbitrary, this proves
\[
\mathbb{E}\big[\widehat U_k\mid \mathcal F_{k-1}\big]=\mathbf 0.
\]

{Finally, the moment bounds hold with \(c=c'=2\). Indeed, \(V_k=0\), and the bounds from condition \textbf{(i)} imply that the martingale differences \(\{\tilde M_k\}_k\) and \(\{M_k\}_k\) are uniformly bounded. Together with \Cref{as:stepsize}-\ref{asitem2}, this verifies condition \textbf{(v)}.}
\end{proof}

\myitem{\textbf{(vi)}}
\begin{proof}
For a fixed policy \(\pi\in\Pi\), the fast-timescale differential inclusion associated with \Cref{alg:Decoup_alg}
decouples across players and, within each player, between the \(q\)- and \(d\)-coordinates, resulting in
\begin{align}
\frac{d}{dt}q^i_t(s,\cdot) &\in \Omega^{\eta}_{|\Acal^i|}\Big(\big[\bellman^{i}_{ \pi  } q^{ i}_t \big](s,\cdot)-q^i_t(s,\cdot)\Big), \label{eq:q_fast_block}\\
\frac{d}{dt}d^{i,\bar s}_t(s,\cdot) &\in \Omega^{\eta}_{|\Acal^i|}\Big(\big[\mathcal{D}^{i,\bar{s}}_{\pi  }  d^{i,\bar{s}}_t \big](s,\cdot)-d^{i,\bar s}_t(s,\cdot)\Big), \qquad \forall \bar s\in\Scal. \label{eq:d_fast_block}
\end{align}

For the \(q\)-block, define the discounted MDP with state space \(\Scal\), action space \(\Acal^i\), reward \(r^i_{\pi}(s,a^i):=r^i(s,a^i,\pi^{-i})\), and transition kernel \(p_{\pi}(s' \mid s,a^i):=p(s' \mid s,a^i,\pi^{-i})\). This is a well-defined finite discounted MDP: \(p_\pi(\cdot\mid s,a^i)\) is a stochastic kernel, \(r^i_\pi\) is bounded by \(\bar r\), and \(\gamma\in(0,1)\). Hence {\citep[Lemma~5.3]{ref:Leslie13}} applies to \eqref{eq:q_fast_block}, yielding a unique globally attracting fixed point $\bar Q^{ i}_{\pi}(s,a^i)$ that satisfies
\begin{equation}\label{eq:temp_fixed_point}
    \bar Q^{ i}_{\pi}(s,a^i) = r^i(s,a^i,\pi^{-i}) + \gamma \sum_{\tilde s }p(\tilde s|s,a^i,\pi^{-i})\mathbb{E}_{\tilde{a}^i}[\bar Q^{ i}_{\pi}(\tilde s,\tilde a^i)].
\end{equation}
From the definition of the $Q$-function for a Markov game we have
\begin{align}
    Q^i_\pi(s,a) &= r^i(s,a)+\gamma \sum_{\tilde s}p(\tilde s|s,a)\mathbb{E}_{\tilde{a}\sim\pi}[ Q^i_\pi(\tilde s,\tilde a)]\\
    \Rightarrow Q^i_\pi(s,a^i,\pi^{-i}) &= \mathbb{E}_{a^{-i}\sim\pi^{-i}}[ Q^i_\pi(s,a^i,a^{-i})]\\
    &=r^i(s,a^i,\pi^{-i}) + \gamma \sum_{\tilde s }p(\tilde s|s,a^i,\pi^{-i})\mathbb{E}_{\tilde{a}^i\sim\pi^i}[Q^i_\pi(\tilde s,\tilde a^i,\pi^{-i})].
\end{align}

Hence \(Q^i_\pi(s,a^i,\pi^{-i})\) solves \eqref{eq:temp_fixed_point} and since \eqref{eq:temp_fixed_point} has a unique solution we get that the globally attracting fixed point $\bar Q^{ i}_{\pi}(s,a^i)=Q^i_\pi(s,a^i,\pi^{-i})$ for all $(s,a^i)\in\Scal\times\Acal^i$.

The same argument applies to the \(d\)-block. Indeed, for each \(\bar s\in\Scal\), the operator \(\mathcal D^{i,\bar{s}}_\pi\) is the Bellman operator of a discounted MDP with the same kernel \(p_\pi\) and bounded reward \(r(s,a)=\mathds{1}_{(s=\bar s)}\in[0,1]\). Therefore \eqref{eq:d_fast_block} has a unique globally attracting fixed point, denoted \(\bar d^{i,\bar s}_\pi(\cdot,\cdot)\), which equals the $Q$-value of the MDP given by
\begin{align*}
\mathbb{E}\Big[\sum_{k=0}^{\infty}\gamma^k\mathds{1}_{(s_k=\bar{s})}\Big\vert s_0=s,a^i_0=a^i,a_k\sim\pi(s_k)\Big]=:d^{i,\bar{s}}_\pi(s,a^i).
\end{align*}

Finally, continuity of \(\bar Q^i_\pi\) and \(d^{i,\bar{s}}_\pi\) with respect to \(\pi\) is proven in \Cref{lem:q_drift}.
Consequently,
\begin{align*}
\Psi(\pi)=\begin{bmatrix}\bar Q^{ i}_{\pi} \\ \bar{d}_{\pi}\end{bmatrix}:= \begin{bmatrix} Q^{ i}_{\pi}(\cdot,\cdot,\pi^{-i}) \\ d^{i,\bar{s}}_{\pi}(\cdot,\cdot)\end{bmatrix}
\end{align*}
is bounded, continuous and single valued.
\end{proof}
\end{enumerate}

\subsection{Slow Timescale Analysis}\label{subsec:slow_analysis}

\begingroup
Having verified conditions \textbf{(i)}--\textbf{(vi)} of \Cref{thm:SlowConvergence}, {it remains to verify the hypotheses concerning} the slow-timescale differential inclusion \eqref{eq: app_slow_appendix} which, in our setting, becomes\footnote{Notice that because the asynchrony in the policy update is across states but not actions, we use the set $\Omega^\eta=[\eta,1]$ instead of $\Omega^\eta_{|\Acal^i|}$ in \eqref{eq:policy_diff_de}, see \citep[Sections~3.3 and~5]{ref:Leslie13} for a complete discussion.  }
\begin{align}\label{eq:policy_diff_de}
    &\frac{d}{dt}{\pi}^i_t(s) \in \Omega^{\eta} \lr{\underline{\mathrm{br}}^{\tau/D^{\pi_t}(s)}(Q^{ i}_{\pi_t}(s,\cdot,\pi_t^{-i}))   -  \pi ^i_{t}(s)   },  \quad \text{for all }i\in [N], s\in S ,
\end{align}
where $D^{\pi}(s):=\sum_{s_0\in\Scal}d^{\pi}(s\vert s_0)$, and, after replacing the fast-timescale iterates by their frozen-policy limits, for all $i\in[N]$,
\begin{align}
    \widehat D^i_t(s)&=\sum_{s_0\in\Scal}\hat d^i_t(s\vert s_0)=\sum_{s_0\in\Scal}\sum_{a^i}\pi_t^i(s_0,a^i)d_{\pi_t}^{i,s}(s_0,a^i)\nonumber\\
    &=\sum_{s_0\in\Scal}\mathbb{E}_{a^i\sim\pi_t^i}\Big[\mathbb{E}_{a^{-i}\sim\pi_t^{-i}}\big[\sum_k \gamma^k\mathds{1}_{\{s_k=s\}}\vert s_0,a^i\big]  \Big]\nonumber\\
    &=\sum_{s_0\in\Scal}\mathbb{E}_{\pi_t}\Big[\sum_k \gamma^k\mathds{1}_{\{s_k=s\}}\vert s_0\Big] =\sum_{s_0\in\Scal}d^{\pi_t}(s\vert s_0)=D^{\pi_t}(s).
\end{align}
From now on, for a fixed policy $\pi$, we refer to the soft best response (which is unique) as $\pi^{i,\dagger}_\pi(s) :=\underline{\mathrm{br}}^{\tau/D^{\pi}(s)}( Q^{ i}_{\pi}(s,\cdot,\pi^{-i}))$ for conciseness. We analyze \eqref{eq:policy_diff_de} using a Lyapunov function defined as
\begin{align}\label{eq:lyapunov_de}
\Lambda(\pi) = \max_{\bar{\pi}\in\Pi} \Big\{\sum_{s_0\in\Scal}\big(\Phi_{\bar{\pi} }(s_0) - \Phi_{\pi }(s_0)\big) + \tau\sum_{s'\in\Scal}\sum_{j\in[N]}\Big(H \big(\bar{\pi}^j(s')\big)-H\big(\pi^j(s')\big)\Big) \Big\}.
\end{align}
{The following lemma establishes the Lyapunov properties required by \Cref{thm:SlowConvergence} and identifies the limiting policies as approximate Nash equilibria.}

\begin{lemma}\label{lemma:DE_convergence}
\begingroup
For any Markov potential game satisfying \Cref{as:spec_basic}, define
\[
\mathcal E:=\{\pi\in C:\pi^i(s)=\pi^{i,\dagger}_\pi(s)
\text{ for every }i\in[N],\ s\in\Scal\}.
\]
Then the following statements hold:
\begin{enumerate}[(i),leftmargin=0.8cm]
\item The function $\Lambda$ in \eqref{eq:lyapunov_de} is continuous on $C$. For every $\eta\in(0,1]$, every solution $\pi:[0,\infty)\to C$ of \eqref{eq:policy_diff_de} satisfies $\Lambda(\pi_t)\leq\Lambda(\pi_0)$ for all $t\geq0$, with strict inequality whenever $t>0$ and $\pi_0\notin\mathcal E$.
\item The set $\mathcal E$ is closed and consists of $\epsilon$-approximate Nash equilibria for $\epsilon=\frac{\tau}{1-\gamma}\max_{i\in[N]}\log|\Acal^i|$.
\item The set $\Lambda(\mathcal E)$ has empty interior in $\mathbb R$.
\end{enumerate}
\endgroup
\kern0pt
\end{lemma}

\begin{proof}
{\noindent\textit{Statement i)}
The terms involving $\bar\pi$ in \eqref{eq:lyapunov_de} contribute a constant after maximization. The entropy terms are continuously differentiable on $C$, and the aggregate potential has continuous derivatives by the policy gradient lemma \citep{ref:RZhang21}. Hence $\Lambda$ is continuously differentiable, and in particular continuous on $C$. Fix $\pi\in C$.} For any $v$ such that for all $s\in\Scal$ and $i\in[N]$, $v_{i,s}\in  \Omega^{\eta} \left(\underline{\mathrm{br}}^{\tau/D^{\pi}(s)}(Q^{i}_{\pi}(s,\cdot,\pi^{-i}))   - \pi^i(s)   \right)$, we have

\begin{align}
&\nabla\Lambda(\pi) ^\top\cdot v\\
&=-\!\sum_{s_0\in\Scal}\sum_{i\in [N]}  \sum_{s\in \Scal}\!\sum_{a^i\in \Acal^i} \!\frac{\partial \Phi_{\pi}(s_0)}{\partial \pi^{i}(s,a^i)}\cdot v_{i,s}(a^i) - \tau\!\!\sum_{s'\in\Scal} \!\sum_{j\in[N]}\!\sum_{i\in [N]}  \sum_{s\in \Scal}\sum_{a^i\in \Acal^i}\!\! \frac{\partial H\big(\pi^j(s')\big)}{\partial \pi^{i}(s,a^i)}\cdot v_{i,s}(a^i)\nonumber\\
&\underset{(a)}{=}-\!\sum_{s_0\in\Scal}\sum_{i\in [N]}  \sum_{s\in \Scal}\!\sum_{a^i\in \Acal^i} \!\frac{\partial \Phi_{\pi}(s_0)}{\partial \pi^{i}(s,a^i)}\cdot v_{i,s}(a^i)  - \tau\sum_{i\in [N]}  \sum_{s\in \Scal}\sum_{a^i\in \Acal^i} \frac{\partial H\big(\pi^i(s)\big)}{\partial \pi^{i}(s,a^i)}\cdot v_{i,s}(a^i)\\
&=-\sum_{i\in [N]}  \sum_{s\in \Scal}\sum_{a^i\in \Acal^i} \Big(\sum_{s_0\in\Scal}\frac{\partial \Phi_{\pi}(s_0)}{\partial \pi^{i}(s,a^i)}  + \tau\frac{\partial H\big(\pi^i(s)\big)}{\partial \pi^{i}(s,a^i)}\Big)\cdot v_{i,s}(a^i)\label{eq:temp1_de},
\end{align}
where $(a)$ follows since $\frac{\partial H\big(\pi^j(s')\big)}{\partial \pi^{i}(s,a^i)}\neq0$ only when $i=j$, and $s=s'$. In a Markov potential game we have $\nabla_{\pi^i}\Phi_{\pi}(s') = \nabla_{\pi^i} V^i_{\pi}(s') $ as shown in \citep[Proposition B.1]{ref:Leonardos21} which combined with \citep[Lemma 3]{ref:RZhang21} gives
\begin{align}
\frac{\partial \Phi_{\pi}(s')}{\partial\pi^i(s,a^i)} =\frac{\partial V^i_{\pi}(s')}{\partial\pi^i(s,a^i)} =d^{\pi}(s\vert s') Q^i_{\pi}(s,a^i, \pi^{-i})    \label{eq:grad_pot_temp_de},
\end{align}
for all $(s',s,a^i)\in\Scal\times\Scal\times\Acal^i$. Hence, summing \eqref{eq:grad_pot_temp_de} over the initial state yields
\begin{align}\label{eq:grad_pot_aggregate_de}
\sum_{s_0\in\Scal}\frac{\partial \Phi_{\pi}(s_0)}{\partial\pi^i(s,a^i)}=D^{\pi}(s)Q^i_{\pi}(s,a^i, \pi^{-i}).
\end{align}
Furthermore, we can characterize the partial derivative of the regularization term as
\begin{align}\label{eq:grad_pot_temp_de2}
    \frac{\partial H\big(\pi^i(s)\big)}{\partial \pi^{i}(s,a^i)} = \frac{\partial }{\partial \pi^{i}(s,a^i)}\sum_{\tilde{a}^i\in\Acal^i}-\pi^{i}(s,\tilde{a}^i)\log\big(\pi^{i}(s,\tilde{a}^i)\big) = -\log\big(\pi^{i}(s,a^i)\big)-1.
\end{align}
Substituting \eqref{eq:grad_pot_aggregate_de} and \eqref{eq:grad_pot_temp_de2} in \eqref{eq:temp1_de} yields
\begin{align}
&\nabla\Lambda(\pi)^\top \cdot v\nonumber\\
&= -\sum_{i\in [N]}  \sum_{s\in \Scal}\sum_{a^i\in \Acal^i} \Big(\sum_{s_0\in\Scal}\frac{\partial \Phi_{\pi}(s_0)}{\partial \pi^{i}(s,a^i)}  + \tau\frac{\partial H\big(\pi^i(s)\big)}{\partial \pi^{i}(s,a^i)}\Big)\cdot v_{i,s}(a^i) \\
& = -\!\! \sum_{i\in [N]} \sum_{s\in \Scal} \omega^i_s \!\!\sum_{a^i\in \Acal^i}\!\!\big[D^{\pi }(s)Q^i_{\pi }(s,a^i, \pi^{-i}) \!-\!\tau\!\log\big(\pi^{i}(s,a^i)\big)\!-\!\tau\big] \big( \pi^{i,\dagger}_\pi(s,a^i) - \pi^i(s,a^i)\big)\\
&\underset{(a)}{=}-\!\! \sum_{i\in [N]} \sum_{s\in \Scal} \omega^i_s  \!\!\sum_{a^i\in \Acal^i}\!\!\big[D^{\pi }(s)Q^i_{\pi }(s,a^i, \pi^{-i}) \!-\!\tau\!\log\big(\pi^{i}(s,a^i)\big) \big] \big( \pi^{i,\dagger}_\pi(s,a^i) - \pi^i(s,a^i)\big)\label{eq:temp2_de},
\end{align}
for some $\omega^i_s\in\Omega^\eta$ where $(a)$ follows from the fact that $\sum_{a^i}\big[\pi^{i,\dagger}_\pi(s,a^i) - \pi^i(s,a^i)\big]=0$. Now, we use the closed-form solution to the smoothed best response problem (see \citep{ref:Gao18} for a complete discussion of the softmax function) given by
\begin{align}\label{eq:softmax}
    \pi^{i,\dagger}_\pi(s,a^i) &= \frac{\exp\big(\frac{1}{\tau/D^{\pi}(s)}Q^i_{\pi}(s,a^i, \pi^{-i})\big)}{\sum_{\bar{a}^i\in\Acal^i}\exp\big(\frac{1}{\tau/D^{\pi}(s)}Q^i_{\pi }(s,\bar{a}^i, \pi^{-i})\big)},
\end{align}
which implies that
\begin{align}
    &\log\big(\pi^{i,\dagger}_\pi(s,a^i)\big)=\frac{1}{\tau/D^{\pi}(s)}Q^i_{\pi }(s,a^i, \pi^{-i})- \overbrace{\log\bigg(\sum_{\bar{a}^i\in\Acal^i}\exp\big(\frac{1}{\tau/D^{\pi}(s)}Q^i_{\pi }(s,\bar{a}^i, \pi^{-i})\big)\bigg)}^{=:C^i_{\pi}(\tau,s)}\nonumber\\
   \Rightarrow \ &D^{\pi}(s)Q^i_{\pi}(s,a^i, \pi^{-i}) = \tau\Big[\log\big(\pi^{i,\dagger}_\pi(s,a^i)\big)+ C^i_{\pi}(\tau,s)\Big]\label{eq:softmax_log_identity}
\end{align}
for all $(s,a^i)\in\Scal\times\Acal^i$. Substituting in \eqref{eq:temp2_de} yields
\begin{align}
    &\nabla\Lambda(\pi) ^\top\cdot v\nonumber\\
    &=\! -\tau\!\! \sum_{i\in [N]} \!\sum_{s\in \Scal} \omega^i_s \!\!\sum_{a^i\in \Acal^i}\!\!\big[\log\!\big(\pi^{i,\dagger}_\pi(s,a^i)\big)\!+ \!C^i_{\pi}(\tau,s)\!-\!\log\!\big(\pi^{i}(s,a^i)\big) \big] \big( \pi^{i,\dagger}_\pi(s,a^i) - \pi^i(s,a^i)\big)\nonumber\\
    &\underset{(a)}{=}\! -\tau\!\! \sum_{i\in [N]} \!\sum_{s\in \Scal} \omega^i_s \!\!\sum_{a^i\in \Acal^i}\!\!\big[\log\!\big(\pi^{i,\dagger}_\pi(s,a^i)\big)\!-\!\log\!\big(\pi^{i}(s,a^i)\big) \big] \big( \pi^{i,\dagger}_\pi(s,a^i) - \pi^i(s,a^i)\big)\nonumber\\
    &\underset{(b)}{=}-\tau\!\! \sum_{i\in [N]} \sum_{s\in \Scal} \omega^i_s \Big(D_{KL}\big(\pi^{i,\dagger}_\pi(s,\cdot)\|\pi_{ }^i(s,\cdot)\big)+D_{KL}\big(\pi_{ }^i(s,\cdot)\|\pi^{i,\dagger}_\pi(s,\cdot)\big) \Big),\label{eq:temp_final}
\end{align}
where $(a)$ follows since $C^i_{\pi}(\tau,s)$ is not a function of $a^i\in\Acal^i$, and both probability vectors sum to one, and $(b)$ follows from the definition of Kullback-Leibler divergence (which is non-negative). {Since $\tau>0$ and $\omega_s^i\geq\eta>0$, this expression is non-positive for every admissible $v$ and equals zero only when $\pi\in\mathcal E$ since each KL divergence vanishes if and only if its two probability vectors coincide.}

{Let $\pi_t$ be a solution in $C$. Since $\Lambda$ is continuously differentiable, its composition with the absolutely continuous path $\pi_t$ is absolutely continuous on every compact time interval. The chain rule and \eqref{eq:temp_final} give, for $t_1<t_2$,
\[
\Lambda(\pi_{t_2})-\Lambda(\pi_{t_1})
=\int_{t_1}^{t_2}\nabla\Lambda(\pi_t)^\top\dot\pi_t\,dt
\leq0.
\]
Thus $\Lambda$ is nonincreasing along the solution. If $\pi_0\notin\mathcal E$, closedness of $\mathcal E$ (shown in \Cref{lem:closed_Nash}) and continuity of $\pi_t$ imply that $\pi_u\notin\mathcal E$ for $0\leq u\leq\delta$, for some $\delta>0$. Equation~\eqref{eq:temp_final} then makes the integrand strictly negative almost everywhere on $(0,\delta)$. Integrating over $[0,\min\{t,\delta\}]$ and using nonincrease thereafter gives $\Lambda(\pi_t)<\Lambda(\pi_0)$ for every $t>0$.}

{\noindent\textit{Statement ii)} {The set $\mathcal E$ is closed by \Cref{lem:closed_Nash}.} Fix $\pi\in\mathcal E$.} For an arbitrary player $i\in[N]$ consider a deviation policy $\bar{\pi}^i\in\Pi^i$ and set $\bar\pi=(\bar\pi^i,\pi^{-i})$. From the multi-agent performance difference lemma \citep[Lemma C.1]{ref:Leonardos21}, we have
\begin{align}
V^{i}_{\bar{\pi}^i,\pi^{-i}}(s') - V^{i}_{\pi}(s') &= \sum_{s\in \Scal}  d^{\bar{\pi}}(s\vert s') \!\sum_{a^i\in \Acal^i}Q^{i}_{\pi}(s,a^i,\pi^{-i}) \big(\bar{\pi}^i(s,a^i)-\pi^i(s,a^i)\big)\\
&\underset{(a)}{\leq}  \sum_{s\in \Scal}  d^{\bar{\pi}}(s\vert s') \frac{\tau}{D^{\pi}(s)}\log|\Acal^i|\\
&\underset{(b)}{\leq} \sum_{s\in \Scal}  d^{\bar{\pi}}(s\vert s') \tau\log|\Acal^i| \underset{(c)}{=} \frac{\tau}{1-\gamma}\log|\Acal^i|,
\end{align}
for all $s'\in\Scal$ where $(a)$ follows from the fact that, by definition of the smoothed best response,
\begin{align}
    \sum_{a^i\in\Acal^i} \pi^i(s,a^i)&Q^i_{\pi }(s,a^i, \pi^{-i})+\frac{\tau}{D^{\pi}(s)}H\big(\pi^i(s)\big)\nonumber\\
    \geq &\sum_{a^i\in\Acal^i} \bar \pi^i(s,a^i)Q^i_{\pi }(s,a^i, \pi^{-i})+\frac{\tau}{D^{\pi}(s)}H\big(\bar \pi^i(s)\big),
\end{align}
and hence
\begin{align}
     \sum_{a^i\in\Acal^i} Q^i_{\pi }(s,a^i, \pi^{-i})[\bar \pi^i(s,a^i)- \pi^i(s,a^i)]&\leq \frac{\tau}{D^{\pi}(s)}\big[H\big(\pi^i(s)\big)-H\big(\bar\pi^i(s)\big)\big]\nonumber\\
     &\leq \frac{\tau}{D^{\pi}(s)}\log|\Acal^i|,
\end{align}
since $0\leq H\big(\mu^i\big)\leq \log|\Acal^i|$ for all $\mu^i\in\Delta(\Acal^i)$; $(b)$ follows by using the lower bound
\[
D^{{\pi}}(s)=\sum_{s_0\in\Scal}d^{{\pi}}(s\vert s_0)\geq d^{{\pi}}(s\vert s)\geq 1
\]
and $(c)$ follows from $\sum_{s}d^{\bar{\pi}}(s\vert s')=\frac{1}{1-\gamma}$. Hence, any $\pi$ such that $\pi^i(s) = \pi^{i,\dagger}_\pi(s)$ for all $i\in[N]$, $s\in\Scal$ is an $\epsilon$-approximate Nash equilibrium with $\epsilon=\frac{\tau}{1-\gamma}\max_{i\in[N]}\log|\Acal^i|$.

\begingroup
\noindent\textit{Statement iii)} In order to show that $\Lambda(\mathcal E)$ has empty interior, we will use Sard's theorem \citep[Chapter~3, Theorem~1.3]{ref:Hirsch76} which states that the set of critical values of a smooth real-valued function on an open set has Lebesgue measure zero. It therefore suffices to show
that every point of $\mathcal E$ is a critical point of $\Lambda$
restricted to the relative interior of $\Pi$, $\operatorname{ri}(\Pi)$, which contains $C$ and consists of policies that assign positive probability to every action.

The function $\Lambda$ is infinitely differentiable on
$\operatorname{ri}(\Pi)$, and hence on $C$. Fix an arbitrary $\pi\in\mathcal E$.
From \eqref{eq:grad_pot_aggregate_de}--\eqref{eq:grad_pot_temp_de2}
and \eqref{eq:softmax_log_identity}, we obtain
\[
\begin{aligned}
\frac{\partial\Lambda}{\partial\pi^i(s,a^i)}
&=
-D^\pi(s)Q_\pi^i(s,a^i,\pi^{-i})
+\tau\bigl(\log\pi^i(s,a^i)+1\bigr)\\
&=
\tau-\tau\log\!\left(
\sum_{\bar a^i\in\Acal^i}
\exp\!\left(
\frac{D^\pi(s)Q_\pi^i(s,\bar a^i,\pi^{-i})}{\tau}
\right)\right).
\end{aligned}
\]
For each fixed player $i$ and state $s$, this expression is independent
of $a^i$, so the corresponding partial derivatives are all equal for $a^i\in\Acal^i$.
Consequently, for any direction $v$ preserving the constraints of the probability
simplex, that is,
$\sum_{a^i\in\Acal^i}v^i(s,a^i)=0$ for every $i$ and $s$, we have
\[
\begin{aligned}
\nabla\Lambda(\pi)^\top v = \sum_{i,s}\sum_{a^i\in\Acal^i}
\frac{\partial\Lambda}{\partial\pi^i(s,a^i)}
v^i(s,a^i) = 0.
\end{aligned}
\]
Hence, we get that the directional derivative, in every direction preserving the simplex constraints, is zero, which implies that $\pi$ is a critical point of $\Lambda$ restricted to $\operatorname{ri}(\Pi)$; since $\pi\in\mathcal E$ was arbitrary, every point of $\mathcal E$ is a critical point. Sard's theorem \citep[Chapter~3, Theorem~1.3]{ref:Hirsch76} therefore implies that $\Lambda(\mathcal E)$ has Lebesgue measure zero and hence empty interior.
\endgroup
\end{proof}

{By \Cref{lemma:DE_convergence}, the additional hypotheses of \Cref{thm:SlowConvergence} hold with $W=\Lambda$ and $\mathcal C=\mathcal E$. Thus $\operatorname{dist}(\pi_k,\mathcal E)\to0$ almost surely. \Cref{lemma:DE_convergence}(ii) and the stated bound on $\tau$ complete the proof of \Cref{thm:main_decoup}.}
\endgroup

\section{Auxiliary Results for the Proof of \Cref{thm:main_decoup}}\label{sec:app_useful}

In this section we provide some intermediate results that play a key role in the proof of \Cref{thm:main_decoup}.

\begingroup
\subsection{Ergodicity of the Chain over the Updated Components}

\begin{lemma}\label{lem:MC_ergodic}
Suppose that \Cref{as:spec_basic} holds. Fix any policy $\pi$ with all positive probabilities, i.e., $\pi^i(s,a^i)>0$ for all $i\in[N]$ and $(s,a^i)\in\Scal\times\Acal^i$. The Markov chain induced by the transition probabilities \eqref{eq:state_trans_h_decentralized} over the state-action space $\Scal\times\Acal$ is irreducible and aperiodic.
\end{lemma}
\begin{proof}
Let $\bar\pi$ be a stationary joint policy whose induced Markov chain over $\Scal$ is irreducible and aperiodic, whose existence is guaranteed by \Cref{as:spec_basic}. Denote its state transition matrix by
\[
\bar P(s'\mid s):=\sum_{\bar a\in\Acal}\bar\pi(s,\bar a)p(s'\mid s,\bar a).
\]
We first show irreducibility of the Markov chain over $\Scal\times\Acal$ under $\pi$. Fix arbitrary state-action pairs $(s,a)$ and $(s',a')$. Choose $s_1\in\Scal$ such that $p(s_1\mid s,a)>0$, which exists because $p(\cdot\mid s,a)$ is a probability distribution. Since $\bar P$ is irreducible, there exist an integer $m\geq1$ and states $s_1,s_2,\ldots,s_m=s'$ such that
\[
\bar P(s_{\ell+1}\mid s_\ell)>0,\qquad \ell=1,\ldots,m-1.
\]
For each $\ell=1,\ldots,m-1$, positivity of the preceding sum implies that there is an action profile $\bar a_\ell\in\Acal$ such that $\bar\pi(s_\ell,\bar a_\ell)p(s_{\ell+1}\mid s_\ell,\bar a_\ell)>0$. If $m=1$, then $s_1=s'$ and the direct transition from $(s,a)$ to $(s',a')$ has probability $p(s'\mid s,a)\pi(s',a')>0$. If $m\geq2$, then, because $\pi$ assigns positive probability to every action profile at every state, the state-action path
\[
(s,a)\to (s_1,\bar a_1)\to (s_2,\bar a_2)\to\cdots\to (s_{m-1},\bar a_{m-1})\to (s_m,a')=(s',a')
\]
has positive probability under the kernel \eqref{eq:state_trans_h_decentralized}. Thus every state-action pair can reach every other state-action pair, and the chain is irreducible.

We next show aperiodicity. Fix any $(s,a)\in\Scal\times\Acal$ and choose $s_1\in\Scal$ such that $p(s_1\mid s,a)>0$. Since the finite-state transition matrix $\bar P$ is irreducible and aperiodic, there exists an integer $m_0$ such that $\bar P^m(s\mid s_1)>0$ for every $m\geq m_0$. In particular, there are positive-probability state paths from $s_1$ to $s$ of lengths $m_0$ and $m_0+1$. As in the irreducibility argument, the positive-probability transitions in each state path can be realized by action profiles and then lifted to the state-action chain under $\pi$, because $\pi$ has full support. Prepending the transition from $(s,a)$ to a state-action pair with state $s_1$, and selecting action profile $a$ upon the final arrival at state $s$, gives return paths from $(s,a)$ to itself of lengths $m_0+1$ and $m_0+2$. These consecutive return lengths have greatest common divisor one. Hence $(s,a)$ has period one; irreducibility then implies that the entire state-action chain is aperiodic.
\end{proof}
\endgroup

\subsection{Properties of Smoothed Best Response and Nash Equilibria}

\begingroup
\begin{lemma}\label{lem:closed_Nash}
    The set $\{ \pi\in\Pi: \pi^i(s)=\underline{\mathrm{br}}^{\tau/D^{\pi}(s)}( Q^{ i}_{\pi}(s,\cdot,{\pi}^{-i}))\quad\forall i\in[N],s\in\Scal\}$ is a closed set, where $D^\pi(s):=\sum_{s_0\in\Scal}d^\pi(s\vert s_0)$.
\end{lemma}
\begin{proof}
    We can characterize the set $ \{ \pi\in\Pi: \pi^i(s)=\underline{\mathrm{br}}^{\tau/D^{\pi}(s)}( Q^{ i}_{\pi}(s,\cdot,{\pi}^{-i}))\quad\forall i\in[N],s\in\Scal\}$ as the inverse image of the closed set $\{0\}$ under the function $T:\Pi\rightarrow\mathbb{R}$ defined as
    \begin{align}
        T(\pi) := \sum_{i\in[N]}\sum_{s\in\Scal} \|\pi^i(s) -\underline{\mathrm{br}}^{\tau/D^{\pi}(s)}( Q^{ i}_{\pi}(s,\cdot,{\pi}^{-i})) \|_2.
    \end{align}

    As established in \Cref{lem:q_drift} given next, $Q^{i}_{\pi}(s,\cdot, \pi^{-i})$ and $d^{i,s}_{\pi}(s_0,\cdot)$ are continuous with respect to $\pi$. Hence $d^{\pi}(s\vert s_0)= \sum_{a^i}\pi^i(s_0,a^i)d^{i,s}_{\pi}(s_0,a^i)$ is continuous with respect to $\pi$ for each $s_0$, and so is $D^\pi(s)=\sum_{s_0\in\Scal}d^\pi(s\vert s_0)$. Moreover, $D^\pi(s)\geq d^\pi(s\vert s)\geq1$. Noting that the softmax operator is continuous over its input \citep{ref:Gao18}, continuity of $\frac{D^{\pi}(s)}{\tau} Q^{ i}_{\pi}(s,\cdot,{\pi}^{-i})$ implies that $\underline{\mathrm{br}}^{\tau/D^{\pi}(s)}( Q^{ i}_{\pi}(s,\cdot,{\pi}^{-i}))$ is continuous with respect to $\pi$, as it is a composition of continuous functions of $\pi$. Overall, the function $T$ is defined as the sum of Euclidean norms of an expression that is continuous with respect to $\pi$; hence $T$ is a continuous function of $\pi$. This concludes the proof as the set $\{ \pi\in\Pi: \pi^i(s)=\underline{\mathrm{br}}^{\tau/D^{\pi}(s)}( Q^{ i}_{\pi}(s,\cdot,{\pi}^{-i}))\quad\forall i\in[N],s\in\Scal\}$ is equivalent to the preimage of the closed set $\{0\}$ under the function $T$, and the preimage of a closed set under a continuous function is always closed.
\end{proof}
\endgroup

\subsection{Properties of the Differential Inclusion Governing $Q$-function Estimates}
\begin{lemma}\label{lem:q_drift}

    For all $i\in[N]$, $(s,a^i)\in\Scal\times\Acal^i$, and $\bar{s}\in\Scal$, $Q^{i}_{\pi}(s, a^i,\pi^{-i})$ and $d^{i,\bar{s}}_{\pi}(s,a^i)$ are continuous with respect to $\pi$.
\end{lemma}
\begin{proof}

    Consider two policies $\pi,\bar{\pi}\in\Pi$, and let their corresponding unique fixed points under the Bellman operator be denoted by $\bar Q^{i}_{\pi}$ and $\bar Q^{i}_{\bar{\pi}}$, respectively. By adding and subtracting the term $\bellman^{i}_{\pi} \bar Q^{i}_{\bar{\pi}}$, we can invoke the triangle inequality and the $\gamma$-contraction property of the operator $\bellman^{i}_{\pi}$, see e.g. \citep[Lemma 2.5]{ref:Bertsekas96}, to bound the distance between these two fixed points as
    \begin{align}
        \|\bar Q^{i}_{\pi} - \bar Q^{i}_{\bar{\pi}}\|_\infty &= \|\bellman^{i}_{\pi} \bar Q^{i}_{\pi} - \bellman^{i}_{\bar{\pi}} \bar Q^{i}_{\bar{\pi}}\|_\infty \nonumber\\
        &\leq \|\bellman^{i}_{\pi} \bar Q^{i}_{\pi} - \bellman^{i}_{\pi} \bar Q^{i}_{\bar{\pi}}\|_\infty + \|\bellman^{i}_{\pi} \bar Q^{i}_{\bar{\pi}} - \bellman^{i}_{\bar{\pi}} \bar Q^{i}_{\bar{\pi}}\|_\infty \nonumber\\
        &\leq \gamma \|\bar Q^{i}_{\pi} - \bar Q^{i}_{\bar{\pi}}\|_\infty + \|\bellman^{i}_{\pi} \bar Q^{i}_{\bar{\pi}} - \bellman^{i}_{\bar{\pi}} \bar Q^{i}_{\bar{\pi}}\|_\infty\\
        \Rightarrow\|\bar Q^{i}_{\pi} - \bar Q^{i}_{\bar{\pi}}\|_\infty &\leq \frac{1}{1-\gamma} \|\bellman^{i}_{\pi} \bar Q^{i}_{\bar{\pi}} - \bellman^{i}_{\bar{\pi}} \bar Q^{i}_{\bar{\pi}}\|_\infty\label{eq:temp_continuity}.
    \end{align}
    We now bound the right-hand side. Let $\bar{r} = \max_{j,s,a} |r^j(s,a)|$ denote the maximum absolute reward, which guarantees the standard bound $\|\bar Q^{i}_{\bar{\pi}}\|_\infty \leq \frac{\bar{r}}{1-\gamma}$. Expanding the Bellman operator evaluated at the fixed $Q$-function $\bar Q^{i}_{\bar{\pi}}$ for a given state-action pair $(s,a^i)$, we get
    \begin{align*}
        \big|\big[\bellman^{i}_{\pi} \bar Q^{i}_{\bar{\pi}}\big](s,a^i) &- \big[\bellman^{i}_{\bar{\pi}} \bar Q^{i}_{\bar{\pi}}\big](s,a^i)\big| \leq \text{Term I} + \gamma \cdot\text{Term II},
    \end{align*}
    where
    \begin{align*}
         \text{Term I}&:= \big| r^i(s,a^i,\pi^{-i}) - r^i(s,a^i,\bar{\pi}^{-i}) \big|  \\
         \text{Term II}&:=\bigg| \sum_{s'\in\Scal} p(s'|s,a^i,\pi^{-i}) \sum_{\bar{a}^i\in\Acal^i} \pi^i(s',\bar{a}^i) \bar Q^{i}_{\bar{\pi}}(s',\bar{a}^i) \\
         &\hspace{3cm}- \sum_{s'\in\Scal} p(s'|s,a^i,\bar{\pi}^{-i}) \sum_{\bar{a}^i\in\Acal^i} \bar{\pi}^i(s',\bar{a}^i) \bar Q^{i}_{\bar{\pi}}(s',\bar{a}^i) \bigg|.
    \end{align*}
    To bound \textbf{Term I}, we expand the expected reward over the opponents' joint policy, $\pi^{-i}(s,a^{-i}) = \prod_{j \neq i} \pi^j(s,a^j)$, and use the bound on maximum absolute reward to get
    \begin{align*}
        \text{Term I} &= \bigg| \sum_{a^{-i} \in \Acal^{-i}} \big( \pi^{-i}(s,a^{-i}) - \bar{\pi}^{-i}(s,a^{-i}) \big) r^i(s,a^i,a^{-i}) \bigg| \\
        &\leq \bar{r} \sum_{a^{-i} \in \Acal^{-i}} \big| \pi^{-i}(s,a^{-i}) - \bar{\pi}^{-i}(s,a^{-i}) \big| \leq \bar{r} \sum_{j \neq i} \|\pi^j(s,\cdot) - \bar{\pi}^j(s,\cdot)\|_1,
    \end{align*}
    where the final inequality is a standard $L_1$ total variation bound for product distributions, see e.g. \citep[Proposition 1.4]{ref:Graczyk22}. To bound \textbf{Term II}, we add and subtract the cross-term
    \[ \sum_{s'} p(s'|s,a^i,\pi^{-i}) \sum_{\bar{a}^i} \bar{\pi}^i(s',\bar{a}^i) \bar Q^{i}_{\bar{\pi}}(s',\bar{a}^i)
    \]
    inside the absolute value, and apply the triangle inequality to get
    \begin{align*}
        \text{Term II} &\leq \sum_{s'\in\Scal} p(s'|s,a^i,\pi^{-i}) \sum_{\bar{a}^i\in\Acal^i} \big| \pi^i(s',\bar{a}^i) - \bar{\pi}^i(s',\bar{a}^i) \big| \, \big| \bar Q^{i}_{\bar{\pi}}(s',\bar{a}^i) \big| \\
        &\quad + \sum_{s'\in\Scal} \big| p(s'|s,a^i,\pi^{-i}) - p(s'|s,a^i,\bar{\pi}^{-i}) \big| \left| \sum_{\bar{a}^i\in\Acal^i} \bar{\pi}^i(s',\bar{a}^i) \bar Q^{i}_{\bar{\pi}}(s',\bar{a}^i) \right|.
    \end{align*}
    Using the uniform bound $\|\bar Q^{i}_{\bar{\pi}}\|_\infty \leq \frac{\bar{r}}{1-\gamma}$ on both sums yields
    \begin{align*}
        \text{Term II} &\leq \frac{\bar{r}}{1-\gamma} \max_{s'\in\Scal} \|\pi^i(s',\cdot) - \bar{\pi}^i(s',\cdot)\|_1 \\
        &\hspace{0.5cm}+ \frac{\bar{r}}{1-\gamma} \sum_{s'\in\Scal} \sum_{a^{-i}\in\Acal^{-i}} \big| \pi^{-i}(s,a^{-i}) - \bar{\pi}^{-i}(s,a^{-i}) \big| p(s'|s,a^i,a^{-i}) \\
        &= \frac{\bar{r}}{1-\gamma} \max_{s'\in\Scal} \|\pi^i(s',\cdot) - \bar{\pi}^i(s',\cdot)\|_1 + \frac{\bar{r}}{1-\gamma} \sum_{a^{-i}\in\Acal^{-i}} \big| \pi^{-i}(s,a^{-i}) - \bar{\pi}^{-i}(s,a^{-i}) \big| \\
        &\leq \frac{\bar{r}}{1-\gamma} \max_{s'\in\Scal} \|\pi^i(s',\cdot) - \bar{\pi}^i(s',\cdot)\|_1 + \frac{\bar{r}}{1-\gamma} \sum_{j \neq i} \|\pi^j(s,\cdot) - \bar{\pi}^j(s,\cdot)\|_1.
    \end{align*}

    Combining the bounds for Term I and Term II, and taking the supremum over all $(s,a^i)$, we obtain a global Lipschitz bound as
    \begin{align*}
        &\|\bellman^{i}_{\pi} \bar Q^{i}_{\bar{\pi}} - \bellman^{i}_{\bar{\pi}} \bar Q^{i}_{\bar{\pi}}\|_\infty \\
        &\leq \bar{r} \max_{s\in\Scal}\sum_{j \neq i} \|\pi^j(s,\cdot) - \bar{\pi}^j(s,\cdot)\|_1 \\
        &\quad + \gamma \frac{\bar{r}}{1-\gamma} \left( \max_{s'\in\Scal} \|\pi^i(s',\cdot) - \bar{\pi}^i(s',\cdot)\|_1 + \max_{s\in\Scal}\sum_{j \neq i} \|\pi^j(s,\cdot) - \bar{\pi}^j(s,\cdot)\|_1 \right) \\
        &\leq \left( \bar{r} + \frac{2\gamma \bar{r}}{1-\gamma} \right) D_{\max}(\pi, \bar{\pi}) = \frac{(1+\gamma)\bar{r}}{1-\gamma} D_{\max}(\pi, \bar{\pi}),
    \end{align*}
    where we define $D_{\max}(\pi, \bar{\pi}) := \max_{s \in \Scal} \sum_{j=1}^N \|\pi^j(s,\cdot) - \bar{\pi}^j(s,\cdot)\|_1$ as a distance metric on the joint policy space $\Pi$. Substituting this Lipschitz bound back into \eqref{eq:temp_continuity}, we get
    \begin{align}
        \|\bar Q^{i}_{\pi} - \bar Q^{i}_{\bar{\pi}}\|_\infty \leq \frac{(1+\gamma)\bar{r}}{(1-\gamma)^2} D_{\max}(\pi, \bar{\pi}).
    \end{align}
    Because $\frac{(1+\gamma)\bar{r}}{(1-\gamma)^2}$ is a finite constant, the mapping $\pi \mapsto \bar Q^{i}_{\pi}$ is globally Lipschitz continuous with respect to the joint policy $\pi$. Therefore, as $\pi \to \bar{\pi}$, $\|\bar Q^{i}_{\pi} - \bar Q^{i}_{\bar{\pi}}\|_\infty \to 0$. Hence $Q^{i}_{\pi}(s, a^i,\pi^{-i})$ is a continuous function of $\pi$. The same argument applies to $d^{i,\bar{s}}_{\pi}(s, a^i)$ as it corresponds to the $Q$-value of the MDP where the reward function is replaced with $\mathds{1}_{\{s_k=\bar{s}\}}$. Hence we get that both $Q^{i}_{\pi}(s, a^i,\pi^{-i})$ and $d^{i,\bar{s}}_{\pi}(s,a^i)$ are continuous with respect to $\pi$ for all $(s,a^i)\in\Scal\times\Acal^i$, $\bar{s}\in\Scal$.
\end{proof}

\begingroup
\kern0pt
\section{Numerical Parameters and Theoretical Bounds}\label{sec:numerical_parameters}

\paragraph{Initialization and parameter search.}
Policies are initialized uniformly. For \Cref{alg:Decoup_alg}, we set
$q_0^i(s,a^i)=2$ and set $\hat d_0^{i,\bar s}(s,a^i)$ to $1$ when $s=\bar s$
and $0.01$ otherwise. For the algorithm in \citep{ref:Manxi23}, we use the initialization specified therein, which is
$q_0^i(s,a^i)=0$.
The grid search for the rest of the parameters includes
$c_Q\in\{0.50,0.55,0.65,0.75\}$,
$c_\pi\in\{0.80,0.85,0.90,1.00\}$,
$a_\pi,a_Q\in\{0.5,1\}$,
$\tau\in\{10^{-3},5\cdot10^{-3},10^{-2},5\cdot10^{-2},10^{-1}\}$,
and $\theta\in\{0.02,0.05,0.1,0.2\}$.
Specifically, it includes the parameters used in \citep{ref:Manxi23}.
The choices reported in \Cref{sec:numerics} minimize the final Nash gap
among the tested configurations for a horizon of $10^6$ iterations. The chosen configuration displayed in
\Cref{fig:routing-gap-experiments} is then evaluated over $20$ independent runs
of $10^7$ iterations.

\paragraph{Evaluating the theoretical bounds.}

We next evaluate the approximation parameters appearing in the asymptotic theorems. 
{For the proposed \Cref{alg:Decoup_alg}, \Cref{thm:main_decoup} gives
\[
    \epsilon_{\mathrm{Alg\ \! 1}}(\tau)
    =
    \frac{\tau\max_i\log|\mathcal A^i|}
         {1-\gamma} \Rightarrow\epsilon_{\mathrm{Alg\ \! 1}}(10^{-3})
    = 
    6.93\cdot 10^{-3}.
\]}
{For the routing instance, define the baseline-specific quantity
\[
\underline p_{\mathrm{route}}
:=\min_{s,a,s'}p(s'\mid s,a)
=\min\{\lambda_1,1-\lambda_1,\lambda_2,1-\lambda_2\}^{2}
=0.04.
\]
This quantity is used only to evaluate the guarantee of \citep{ref:Manxi23}; it does not enter \Cref{thm:main_decoup}.}
From \citep{ref:Manxi23}, the exploration probabilities must satisfy\footnote{{Define $D\!:=\!\frac{1}{1-\gamma}\sup_{i,\pi^{-i}}\!\!\left\|\frac{{\widetilde d}_\mu^{\pi^{i,\dagger},\pi^{-i}}}{\mu} \right\|_\infty\!\!\!$ with $\pi^{i,\dagger}\in\argmax_{\pi^i} V^i_{\pi^i,\pi^{-i}}(\mu)$, $\mu$ denoting the initial state distribution, {$\widetilde d_\mu^{\pi}(s):=(1-\gamma)\mathbb{E}[\sum_k\gamma^k\mathds{1}_{\{s_k=s\}}\mid s_0\sim\mu]$ denoting the normalized visitation distribution used in \citep{ref:Manxi23}}, and $\eta:=\frac{\underline p_{\mathrm{route}}}{A_{\underline p_{\mathrm{route}}}}$ with $A_{\underline p_{\mathrm{route}}}$ satisfying $\sup_m\alpha_{\lfloor \underline p_{\mathrm{route}}m\rfloor}/\alpha_m < A_{\underline p_{\mathrm{route}}}$ and $\sup_m\beta_{\lfloor \underline p_{\mathrm{route}}m\rfloor}/\beta_m < A_{\underline p_{\mathrm{route}}}$.}}
\[
    \sum_{i=1}^N \theta_i
    <
    \epsilon\,
    \frac{\eta(1-\gamma)^2}
         {4\bar r\,N\left(\eta+D/(1-\gamma)\right)},
\quad \text{leading to}\quad
\epsilon_{\mathrm{Mahesh}}(\theta)
    =
    \frac{
        \left(\sum_i\theta_i\right)
        4\bar r\,N\left(\eta+D/(1-\gamma)\right)
    }
    {
        \eta(1-\gamma)^2
    } .
\]
{This quantity is not a Nash-gap bound unless the additional potential-level condition \citep[Assumption 7]{ref:Manxi23} discussed in \Cref{rem:comparison} holds. For the signed routing payoffs, the reward bound used in this comparison is $\bar r=\max_{i,s,a}|r_i(s,a)|=64$.}

Note that the parameters $D$ and $\eta$ from \citep{ref:Manxi23} are difficult to compute; we instead use bounds on these parameters. Namely, we use the lower bound {$D\geq \frac{1}{1-\gamma}$, since both $\widetilde d_\mu^\pi$ and $\mu$ sum to one and therefore $\|\widetilde d_\mu^\pi/\mu\|_\infty\geq1$,} and the upper bound $\eta\leq\bar{\eta}:= \underline p_{\mathrm{route}}^{1+\max\{c_Q,c_\pi\}}$, which imply
\[
    \epsilon_{\mathrm{Mahesh}}(\theta)
    =\frac{
        \left(\sum_i\theta_i\right)
        4\bar r\,N
    }
    {
        (1-\gamma)^2
    }+
    \frac{
        \left(\sum_i\theta_i\right)
        4\bar r\,ND 
    }
    {
        \eta(1-\gamma)^3
    }
    \geq
    \frac{
        \left(\sum_i\theta_i\right)
        4\bar r\,N
    }
    {
        (1-\gamma)^2
    }+
    \frac{
        \left(\sum_i\theta_i\right)
        4\bar r\,N
    }
    {
        \bar{\eta}(1-\gamma)^4
    }
     =3.711\cdot 10^8
\]
for the parameters used in \Cref{fig:routing-gap-main}. Thus, we find that although the empirical Nash gap of the base policy from \citep{ref:Manxi23} is small, the theorem-level bound is very conservative for the parameter value that performs best empirically.

\paragraph{Choosing $\tau$ for a fixed target $\epsilon$.}We also run the inverse calculation by fixing a target approximation level $\epsilon$ and computing the exploration parameter allowed by each theorem. {Based on \Cref{thm:main_decoup}, the inverse calculation for $\epsilon=0.1$ gives
\[
    \tau_{\max}(\epsilon)
    =
    \frac{\epsilon\,(1-\gamma)}
         {\max_i\log|\mathcal A^i|} \Rightarrow\tau_{\max}(0.1)
    =
    1.4427\cdot 10^{-2}.
\]}

For the algorithm from \citep{ref:Manxi23}, fixing homogeneous exploration
\(\theta_i=\theta\) gives
\[
    \theta_{\max}(\epsilon)
    =
    \frac{
        \epsilon\,\eta(1-\gamma)^2
    }
    {
        4\bar r\,N^2\left(\eta+D/(1-\gamma)\right)
    } =
    \frac{
        \epsilon\,(1-\gamma)^2
    }
    {
        4\bar r\,N^2\left(1+\frac{D}{\eta(1-\gamma)}\right)
    }    .
\]
Using the bounds on $D$ and $\eta$ derived above yields
\[
    \theta_{\max}(\epsilon)
    \leq
    \frac{
        \epsilon\,(1-\gamma)^2
    }
    {
        4\bar r\,N^2\left(1+\frac{D}{\eta(1-\gamma)}\right)
    }    \leq 
    \frac{
        \epsilon\,(1-\gamma)^2
    }
    {
        4\bar r\,N^2\left(1+\frac{1}{\bar \eta(1-\gamma)^2}\right)
    }  
    \Rightarrow\theta_{\max}(0.1)
    \leq
    5.3895\cdot 10^{-12}.
\]
{Consequently, every homogeneous exploration probability certified by \citep{ref:Manxi23} must satisfy $\theta<5.3895\cdot10^{-12}$. In \Cref{fig:routing-gap-eps01}, we use the boundary value $\theta=5.3895\cdot10^{-12}$ as an optimistic proxy. Because the exact quantities $D$ and $\eta$ are unknown and the displayed number is only an upper bound on the admissible threshold, {this boundary value is not certified by the theorem's condition}; it is, however, no smaller than any homogeneous value that the theorem certifies and therefore gives the algorithm from \citep{ref:Manxi23} more exploration than a certified choice.}
\endgroup

\end{document}